\documentclass[11pt,a4paper]{article}

\usepackage{amsmath} % AMS Math Package
\usepackage{amsthm} % Theorem Formatting
\usepackage{amssymb} % Math symbols such as \mathbb
\usepackage{microtype}
\usepackage{authblk}

\usepackage[pagebackref,colorlinks,linkcolor=NavyBlue,anchorcolor=blue,citecolor=NavyBlue]{hyperref}
\hypersetup{breaklinks=true}
\usepackage{xurl}

\usepackage[dvipsnames]{xcolor}
\usepackage{tikz}
\usepackage[margin=1in,bottom=1in]{geometry}

\allowdisplaybreaks[3]

\usepackage{xspace}
\usepackage[T1]{fontenc}
\usepackage{lmodern}
\AtBeginDocument{%
  \DeclareFontShape{T1}{cmr}{m}{scit}{<->ssub*cmr/m/sc}{}%
}
\usepackage[utf8]{inputenc}
\usepackage[english]{babel}

\usepackage{enumitem}
\usepackage{booktabs}
\usepackage{array}
\usepackage{threeparttable}
\usepackage{makecell}

\usepackage{mathtools}
\usepackage{thmtools}
\makeatletter
\@ifundefined{newcounteralias}{}{%
  \@ifundefined{thmt@autorefsetup}{}{%
    \renewcommand\thmt@autorefsetup{%
      \@xa\def\csname\thmt@envname autorefname\@xa\endcsname\@xa{\thmt@thmname}%
    }%
  }%
}
\makeatother
\declaretheorem[style=plain,numberwithin=section]{theorem}
\declaretheorem[style=plain,numberlike=theorem]{lemma}
\declaretheorem[style=plain,numberlike=theorem]{definition}
\declaretheorem[style=remark,numberlike=theorem]{remark}

\declaretheorem[style=plain,numberlike=theorem]{fact}
\declaretheorem[style=definition,numberlike=theorem]{problem,conjecture,question}

\numberwithin{equation}{section}

\usepackage[capitalize,noabbrev]{cleveref}
\crefname{fact}{Fact}{Facts}
\Crefname{fact}{Fact}{Facts}

\declaretheorem[style=plain,numberlike=theorem]{corollary}

\DeclarePairedDelimiter\rbra{\lparen}{\rparen}
\DeclarePairedDelimiter\sbra{\lbrack}{\rbrack}
\DeclarePairedDelimiter\cbra{\{}{\}}
\DeclarePairedDelimiter\abs{\lvert}{\rvert}
\DeclarePairedDelimiter\norm{\lVert}{\rVert}

\DeclarePairedDelimiter\ket{\lvert}{\rangle}
\DeclarePairedDelimiter\bra{\langle}{\rvert}
\newcommand{\ketbra}[2]{\ensuremath{\ket{#1}\bra{#2}}}

\DeclareMathOperator*{\E}{\mathbb{E}}
\newcommand{\Tr}{\operatorname{Tr}}
\newcommand{\poly}{\operatorname{poly}}
\newcommand{\Real}{\operatorname{Re}}
\newcommand{\rank}{\operatorname{rank}}
\newcommand{\supp}{\operatorname{supp}}
\newcommand{\binset}{\{0,1\}}

\newcommand{\dd}{\mathrm{d}}
\newcommand{\PauliZ}{Z_{\sfC}}
\newcommand{\CNOT}{\textnormal{\textsc{CNOT}}\xspace}

\newcommand{\QIPbit}{\textnormal{\textsf{QIP}\textsubscript{bit}\xspace}}
\newcommand{\SZK}{\textnormal{\textsf{SZK}}\xspace}
\newcommand{\QSZK}{\textnormal{\textsf{QSZK}}\xspace}

\renewcommand{\H}{\mathrm{H}}
\renewcommand{\S}{\mathrm{S}}
\newcommand{\td}{\mathrm{T}}

\newcommand{\SD}{\textnormal{\textsc{SD}}\xspace}
\newcommand{\QSD}{\textnormal{\textsc{QSD}}\xspace}
\newcommand{\QED}{\textnormal{\textsc{QED}}\xspace}
\newcommand{\QJS}{\ensuremath{\mathrm{QJS}}}

\newcommand{\ii}{\mathrm{i}}            % imaginary unit
\newcommand{\din}{d_{\mathrm{in}}}      % padded input-register dimension
\newcommand{\vecop}{\operatorname{vec}} % vectorization, vec(|x><y|) = |x>|y>

\newcommand{\innerprod}[2]{\langle #1 | #2 \rangle}

\makeatletter
\def\@buildmath#1{%
  \expandafter\def\csname bb#1\endcsname{\ensuremath{\mathbb{#1}}}%
  \expandafter\def\csname bf#1\endcsname{\ensuremath{\mathbf{#1}}}%
  \expandafter\def\csname sf#1\endcsname{\ensuremath{\mathsf{#1}}}%
  \expandafter\def\csname cal#1\endcsname{\ensuremath{\mathcal{#1}}}%
  \expandafter\def\csname rm#1\endcsname{\ensuremath{\mathrm{#1}}}%
  \expandafter\def\csname tt#1\endcsname{\ensuremath{\mathtt{#1}}}%
}
\def\@buildmathletters#1{%
  \ifx#1\relax\else
    \@buildmath{#1}%
    \expandafter\@buildmathletters
  \fi
} % Cycling through letters
\@buildmathletters ABCDEFGHIJKLMNOPQRSTUVWXYZabcdefghijklmnopqrstuvwxyz\relax
\makeatother

\newcommand{\parheading}[1]{%
  \par\addvspace{1em}%
  \noindent\emph{#1}\enspace\ignorespaces%
}

\begin{document}
% Reduce the line spacing between equation and text
\setlength{\abovedisplayskip}{6pt}
\setlength{\belowdisplayskip}{6pt}

\title{Quantum polarization in the full natural regime}
\author[1]{Yupan Liu\thanks{Email: \url{yupan.liu@epfl.ch}}}
\affil[1]{%
  School of Computer and Communication Sciences,\protect\\
  \'Ecole Polytechnique F\'ed\'erale de Lausanne%
}

\date{}
\maketitle

\begin{abstract}
The complexity class Quantum Statistical Zero-Knowledge ($\sf QSZK$) consists of promise problems that admit quantum interactive proof systems with the statistical zero-knowledge property, where closeness is measured by the trace distance. The \textsc{Quantum State Distinguishability Problem} (\textsc{QSD}), introduced by~\hyperlink{cite.Watrous02}{Watrous~(FOCS 2002)}, is thus widely regarded as the canonical $\sf QSZK$-complete problem. For more than two decades, the $\sf QSZK$ containment for $\textsc{QSD}[a,b]$ in the constant-parameter regime was known only for $a^2>b$. Very recently, this containment was strengthened to cover the \emph{natural regime} $a>b$ in~\hyperlink{cite.HL26}{Hu and Liu~(STACS 2027, to appear)}, and the same approach automatically extends to the shrinking gaps $a(n)-b(n)\geq 1/O(\log{n})$. 

In this work, we establish that $\textsc{QSD}[a,b]$ is in $\sf QSZK$ throughout the \emph{full natural regime}, where $a(n)-b(n)\geq 1/{\rm poly}(n)$. To this end, we give a Karp reduction to the \textsc{Quantum Entropy Difference Problem} (\textsc{QED}), introduced by~\hyperlink{cite.BASTS10}{Ben-Aroya, Schwartz, and Ta-Shma~(ToC, 2010)}. 
Our approach connects both sides of the reduction via log-determinants: Coulson's integral formula yields a positive combination of log-determinants approximating the trace distance, while the directional derivative of the von Neumann entropy recovers a log-determinant for \textsc{QED}. Combining quantum decoupling for dimension scaling with a Schur complement, we approximately implement each log-determinant as a \textsc{QED} instance.
\end{abstract}

%%%%%%%%%%%%%%%%%%%%%%%%%%%%%%%%%%%%%%%%%%%%%%%%%%%%%%%%%%%%%%%%%%
\section{Introduction}
\label{sec:intro}

Quantum statistical zero-knowledge (\QSZK{}) was introduced in~\cite{Watrous02} as the quantum counterpart of statistical zero-knowledge (\SZK{})~\cite{GMR89}. Informally, the class \QSZK{} consists of promise problems that admit a quantum interactive proof system in which, on \emph{yes} instances, an all-powerful yet untrusted prover convinces a polynomial-time quantum verifier, while the verifier can efficiently simulate its view of the interaction (the ``snapshot states'') up to a small error with respect to the trace distance.\footnote{The original definition of \QSZK{}~\cite{Watrous02} requires this zero-knowledge property only against the \emph{honest} verifier, who always follows the protocol, and this model turns out to coincide with the more restrictive one against \emph{arbitrary verifiers}~\cite{Watrous09}.}

Inspired by the \SZK{}-complete \textsc{Statistical Difference Problem} (\SD{})~\cite{SV03}, the \textsc{Quantum State Distinguishability Problem} (\QSD{}) was introduced in~\cite{Watrous02} as the canonical \QSZK{}-complete problem and has been central to establishing structural properties of \QSZK{}, such as closure under complement and parallelization to two messages. Concretely, a \QSD{} instance consists of the descriptions of two polynomial-size quantum circuits $Q_0$ and $Q_1$, each acting on $m$ qubits with $k$ specified output qubits. We take $n\coloneqq k$ as the size parameter. For $z\in\binset$, let $\rho_z$ be the state obtained by running $Q_z$ on $\ket{0}^{\otimes m}$ and tracing out all non-output qubits. The promise problem $\QSD[a,b]$ asks whether the \emph{trace distance} $\td(\rho_0,\rho_1)\coloneqq\Tr\rbra{\abs{\rho_0-\rho_1}}/2$, the sole quantum analog of the total variation distance in \SD{}, is at least $a(n)$ for \emph{yes} instances or at most $b(n)$ for \emph{no} instances, where $0\leq b(n)<a(n)\leq 1$. 

Although \QSD{} is \QSZK{}-hard~\cite[Theorem~14]{Watrous02}, the parameter regime of its \QSZK{} containment was confined to the \emph{polarizing regime} $a^2>b$ for a long time. In particular, the containment in~\cite[Theorem~10]{Watrous02} adapts the polarization lemma for the total variation distance in~\cite{SV03} to the trace distance, which requires $a^2>b$. 
In this work, we establish the \QSZK{} containment of \QSD{} throughout the \emph{full natural regime}:

\begin{theorem}[Quantum polarization in the natural regime, informal version of \Cref{thm:main}]
\label{thm:main-informal}
    Let $a(n)$ and $b(n)$ be efficiently computable functions such that $0 \leq b(n) < a(n) \leq 1$. Then 
    \[ \QSD[a,b]\in\QSZK \quad\text{whenever } a(n)-b(n)\ge1/\!\poly(n). \]
\end{theorem}

Before our work, improvements achieving polynomial precision~\cite{Liu23,HL26} remained in the polarizing regime, as in  the classical setting~\cite{BDRV19}. Only very recently, both the \SZK{} and \QSZK{} containments for \SD{} and \QSD{}, respectively, were extended to the \emph{constant natural regime} $a>b$~\cite{HL26} (and automatically hold with logarithmic precision), thereby resolving the first open problem posed by Sahai and Vadhan~\cite{SV03}.
Three months later, a new \SZK{} containment for \SD{} appeared in~\cite{Claude26}, which we observe can be combined with the machinery of~\cite[Lemma~4.6]{HL26} to slightly extend the parameter regime for \QSD{}.\footnote{To extend~\cite[Corollary~5.3]{Claude26} from \SD{} to \QSD{}, let $X\in[0,1]$ be a random variable with tail $\Pr\sbra{X>t}=G(t;\rho_0,\rho_1)$ for $t\ge0$, where $G$ is defined in the proof of~\cite[Lemma~4.6]{HL26}. Equations~(4.1)--(4.4) therein give $\E\sbra{X}=\td(\rho_0,\rho_1)$ and $\E\sbra{\varphi(\mu X)}=\QJS(\rho_++\mu\rho_-,\rho_+-\mu\rho_-)/\ln2$ for $0\leq\mu\le1/2$, where $\rho_\pm=(\rho_0\pm\rho_1)/2$ and $\varphi(x)=1-\H_2((1+x)/2)$. Thus, $X$ replaces the absolute bias in~\cite[Section~6]{Claude26}. The convex polynomial $f$ in~\cite[Lemma~6.1]{Claude26} satisfies $f(\E\sbra{X})\leq\E\sbra{f(X)}\leq\E\sbra{X}$ and $f(a)\geq b+(a-b)^2/2$. The signed approximation in~\cite[Lemma~6.2]{Claude26} then gives a reduction to \QED{} using $2^{O(R)}\poly(1/(a-b))$ copies, with $R(n)\coloneqq \frac{b(n)(1-a(n))}{a(n)(a(n)-b(n))}$. Rounding $a$ down and $b$ up to dyadic rationals within $(a-b)^2/16$ preserves both parameter bounds.}

\Cref{table:regimes} summarizes the progress on the parameter regimes in which $\QSD[a,b]\in\QSZK$. Both approaches in the natural regime~\cite{HL26,Claude26} approximate the trace distance via signed combinations of quantum Jensen--Shannon divergences (\QJS{}), whose coefficients grow too rapidly as the required precision increases. In contrast, our reduction exploits a positive integral representation of the trace norm in terms of log-determinants.

\begin{table}[ht]
\centering
\small
\renewcommand{\arraystretch}{1.2}
\begin{threeparttable}
\begin{tabular}{@{}llc@{}}
\toprule
Reference & Parameter regime & Main tool\\
\midrule
\cite[Theorem~10]{Watrous02} & $a(n)^2-b(n)\geq 1/O(\log{n})$ & Polarization lemma\\
\midrule
\cite[Theorem~4.5]{Liu23} & $a(n)^2-\sqrt{2\ln2}\,b(n)\ge1/\poly(n)$ & \QJS{}\tnote{a}\\
\midrule
\cite[Theorem~B.1]{HL26} & $a(n)^2-b(n)\ge1/\poly(n)$ & Parameterized \QJS{}\\
\midrule
\cite[Theorem~4.4]{HL26} & $a(n)-b(n)\ge1/O(\log n)$ & Signed combination of \QJS{}\\
\midrule
\makecell[l]{\cite[Corollary~5.3]{Claude26}\\\cite[Lemma~4.6]{HL26}} & \makecell[l]{$a(n)-b(n)\ge1/\poly(n)$ and\\[2pt]$\frac{b(n)(1-a(n))}{a(n)(a(n)-b(n))}=O(\log n)$} & \makecell{Jackson kernel and\\ signed combinations of QJS}\\
\midrule
\Cref{thm:main-informal} & $a(n)-b(n)\ge1/\poly(n)$ & \makecell{Positive combination of\\log-determinants as \QED{} instances}\\
\bottomrule
\end{tabular}
\begin{tablenotes}[flushleft]
\footnotesize
\item[a] $\QJS(\rho_0,\rho_1)\coloneqq\S((\rho_0+\rho_1)/2)-(\S(\rho_0)+\S(\rho_1))/2$, where $\S(\rho)\coloneqq-\Tr(\rho\ln\rho)$.
\end{tablenotes}
\caption{Parameter regimes in which $\QSD[a,b]\in\QSZK$.}
\label{table:regimes}
\end{threeparttable}
\end{table}

Beyond serving as the canonical \QSZK{}-complete problem, \QSD{} connects \QSZK{} to quantum interactive proof systems with a laconic prover whose response is very short, paralleling the classical setting introduced in~\cite{GVW02}. More specifically, \QSD{} is complete for $\QIPbit$~\cite{HL26}, the class of promise problems that admit two-message quantum interactive proof systems in which the prover's response is a single classical bit, yielding $\QIPbit[c,s]\subseteq\QSZK$ whenever $c(n)-s(n)\ge1/O(\log n)$~\cite[Theorem~4.1]{HL26}. Combining \Cref{thm:main-informal} with the \QIPbit{}-hardness of $\QSD$~\cite[Theorem~3.7]{HL26} immediately extends this containment to the full natural regime:\footnote{We note that \cite{HL26} uses a different size parameter. To align the two conventions, let $n=\abs{x}$ and pad both outputs in~\cite[Theorem~3.7]{HL26} with zeros to $p(n)$ qubits for a suitable strictly increasing polynomial $p$. Set $(a(p(n)),b(p(n)))=(c(n),s(n))$ and use $(1,0)$ elsewhere.}
\begin{corollary}[$\QIPbit=\QSZK$ in the full natural regime]
\label{cor:QIPbit}
    Let $c(n)$ and $s(n)$ be efficiently computable functions such that $0<s(n)<c(n)<1$. Then
    \[ \QIPbit[c,s]\subseteq\QSZK \quad \text{whenever } c(n)-s(n)\geq 1/\poly(n). \]
    Consequently, $\QIPbit = \QSZK$, where $\QIPbit \coloneqq \cup_{c(n)-s(n)\geq1/\poly(n)} \QIPbit[c,s]$.
\end{corollary}
It is noteworthy that the direction $\QSZK\subseteq\QIPbit$ is direct via~\cite{Watrous02,Watrous09} and was first observed in~\cite[Section~5]{BSW11}.

\subsection{Proof overview}
\label{sec:overview}
We establish \Cref{thm:main-informal} via a deterministic Karp reduction from \QSD{} to the \QSZK{}-complete \textsc{Quantum Entropy Difference Problem} (\QED{}), introduced in~\cite{BASTS10}. 
Informally, given two state-preparation circuits as in \QSD{}, the promise problem $\QED[g]$ asks whether $\S(\rho_0)-\S(\rho_1)$ is at least $g(n)$ (\emph{yes} instances) or at most $-g(n)$ (\emph{no} instances), where $\S(\rho) \coloneqq -\Tr(\rho\ln\rho)$ denotes the von Neumann entropy. In particular, $\QED[g]\in\QSZK$ whenever $g(n)\geq 1/\!\poly(n)$. 
Writing $\rho_\pm\coloneqq(\rho_0\pm\rho_1)/2$, we have $\td(\rho_0,\rho_1)=\norm{\rho_-}_1$. 
Our reduction centers on the \emph{log-determinant kernel}, defined for a square matrix $A$ with nonzero singular values $s_i(A)$ by
\[ F(A)\coloneqq\ln\det(I+A^\dagger A)=\sum\nolimits_{i=1}^{\rank(A)}\ln\rbra*{1+s_i(A)^2}. \]
Log-determinants arise naturally on both sides of the reduction:
\begin{itemize}[leftmargin=*]
    \item \textbf{From the \QSD{} side:} Since $\rho_-$ is Hermitian, Coulson's integral formula~\cite{Coulson40} gives 
    \begin{equation}
        \label{eq:QSD-side-insight}
        \pi\norm{\rho_-}_1=\int_0^\infty F\rbra[\bigg]{\frac{\rho_-}{u}}\,\dd u=\int_0^\infty\ln\det\rbra[\bigg]{I+\frac{\rho_-^2}{u^2}}\,\dd u.
    \end{equation}
    \item \textbf{From the \QED{} side:} Extend $\S(\omega)\coloneqq-\Tr(\omega\ln\omega)$ to unnormalized positive semidefinite matrices. For invertible $MM^\dagger$, the directional derivative of $-\S$ along the maximally mixed direction $I$, analogous to $(x\ln x)'=1+\ln x$, suggests the first-order approximation
    \begin{equation}
        \label{eq:QED-side-insight}
        \S(MM^\dagger)-\S(MM^\dagger+I)\approx \Tr(I)+\ln\det(MM^\dagger).
    \end{equation}
\end{itemize}

However, these two log-determinants take different forms. While \Cref{eq:QSD-side-insight} involves $\ln\det(I+\rho_-^2/u^2)$ even at exponentially small scales $u$, \Cref{eq:QED-side-insight} involves $\ln\det(MM^\dagger)$ for a matrix $M$ built from norm-preserving circuits. Bridging this gap is the role of Steps~2 and~3 in the following four-step reduction:
\begin{equation}\label{eq:overview}
 \text{\footnotesize\makecell{Trace norm\\[-1pt]$\norm{\rho_-}_1$}}
 \!\xrightarrow[\substack{\text{Coulson \&}\\[-1pt]\text{dyadic grid}}]{\text{Step~1}}\!
 \text{\footnotesize\makecell{Discrete\\[-1pt]dyadic sum}}
 \!\xrightarrow[\text{decoupling}]{\text{Step~2}}\!
 \text{\footnotesize\makecell{Rescaled\\[-1pt]kernels}}
 \!\xrightarrow[\substack{\text{Schur}\\[-1pt]\text{complement}}]{\text{Step~3}}\!
 \text{\footnotesize\makecell{Entropy\\[-1pt]differences\\[-1pt] of PSDs}}
 \!\xrightarrow[\substack{\text{LCU \&}\\[-1pt]\text{reference pair}}]{\text{Step~4}}\!
 \text{\footnotesize\QED{}}.
\end{equation}

\paragraph{Step~1: Expressing the trace norm via dyadic cutoffs.}
To see why \Cref{eq:QSD-side-insight} holds and how to discretize it, let $f(x)\coloneqq\ln(1+x^2)$ be the scalar kernel behind $F$.
For a nonzero eigenvalue $y$ of $\rho_-$ and a cutoff $u>0$, setting $x\coloneqq\abs y/u$ shows that $f(x)$ decays quadratically like $x^2=y^2/u^2$ as $x\to0$ ($u\gg\abs y$) and grows only logarithmically like $2\ln x=2\ln(\abs y/u)$ as $x\to\infty$ ($u\ll\abs y$).
The integral $\int_0^\infty f(\abs y/u)\,\dd u$ thus converges at both ends, concentrates around $u\sim\abs y$, and equals $\pi\abs{y}$ by the substitution $u=\abs{y} v$ and the identity $\int_0^\infty \ln\rbra[\big]{1+\frac{1}{v^2}}\dd v = \pi$.
Summing over the eigenvalues of $\rho_-$ gives $\pi\norm{\rho_-}_1=\int_0^\infty F(\rho_-/u)\,\dd u$ (\Cref{lemma:log-determinant-kernel}). Since the integrand is nonnegative, there is no cancellation between large opposite-signed terms.

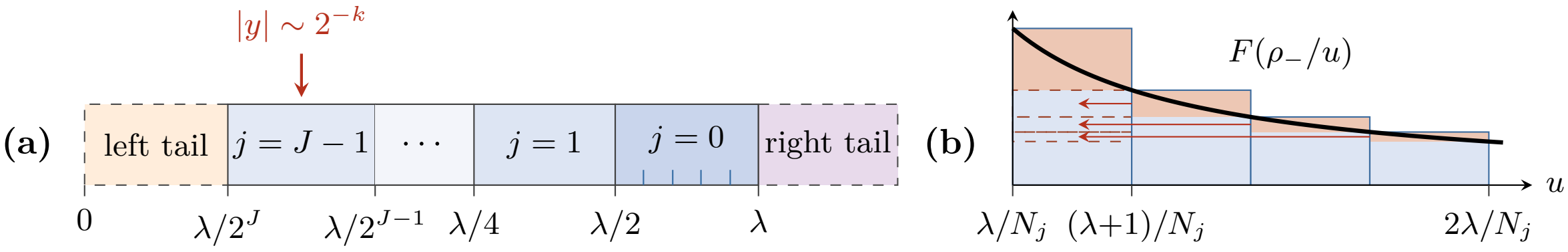
\begin{figure}[ht]
\centering
\begin{tikzpicture}[>=stealth, font=\small]
  % ===== Panel (a): Dyadic tiling on schematic log2(u) scale =====
  \begin{scope}[xshift=0cm]
    \node[anchor=east, font=\small\bfseries] at (-0.18,1.05) {(a)};

    % Partitioned axis bar: y in [0.65, 1.45]
    % 1. Left tail
    \fill[orange!14] (0,0.65) rectangle (1.42,1.45);
    \draw[dashed, black!70] (1.42,1.45) -- (0,1.45) -- (0,0.65) -- (1.42,0.65);
    \node[font=\footnotesize] at (0.71,1.05) {left tail};

    % 2. j = J - 1
    \fill[NavyBlue!10] (1.42,0.65) rectangle (2.88,1.45);
    \draw[black!75] (1.42,0.65) rectangle (2.88,1.45);
    \node[font=\footnotesize] at (2.15,1.05) {$j=J-1$};

    % 3. Ellipsis
    \fill[NavyBlue!4] (2.88,0.65) rectangle (3.86,1.45);
    \draw[black!75] (2.88,1.45) -- (3.86,1.45) (2.88,0.65) -- (3.86,0.65);
    \node[font=\small] at (3.37,1.05) {$\cdots$};

    % 4. j = 1
    \fill[NavyBlue!12] (3.86,0.65) rectangle (5.26,1.45);
    \draw[black!75] (3.86,0.65) rectangle (5.26,1.45);
    \node[font=\footnotesize] at (4.56,1.05) {$j=1$};

    % 5. j = 0 with sub-ticks
    \fill[NavyBlue!20] (5.26,0.65) rectangle (6.68,1.45);
    \draw[black!75] (5.26,0.65) rectangle (6.68,1.45);
    \foreach \x in {5.54,5.83,6.11,6.40} {
      \draw[NavyBlue!80!black] (\x,0.65) -- (\x,0.80);
    }
    \node[font=\footnotesize] at (5.97,1.10) {$j=0$};

    % 6. Right tail
    \fill[Plum!14] (6.68,0.65) rectangle (8.06,1.45);
    \draw[dashed, black!70] (6.68,1.45) -- (8.06,1.45) -- (8.06,0.65) -- (6.68,0.65);
    \draw[black!75] (6.68,0.65) -- (6.68,1.45);
    \node[font=\footnotesize] at (7.37,1.05) {right tail};

    % Smallest eigenvalue scale marker
    \draw[->, thick, BrickRed] (2.15,1.95) -- (2.15,1.52);
    \node[anchor=south, font=\footnotesize, BrickRed] at (2.15,1.93)
      {$\abs y\sim 2^{-k}$};

    % Boundary ticks & labels
    \foreach \x/\lbl in {0/{0}, 1.42/{\lambda/2^J}, 2.88/{\lambda/2^{J-1}}, 3.86/{\lambda/4}, 5.26/{\lambda/2}, 6.68/{\lambda}} {
      \draw[black!75] (\x,0.65) -- (\x,0.54);
      \node[anchor=north, font=\footnotesize] at (\x,0.54) {$\lbl$};
    }
  \end{scope}

  % ===== Panel (b): Monotone Riemann sum telescoping =====
  \begin{scope}[xshift=8.85cm]
    \node[anchor=east, font=\small\bfseries] at (0.14,1.05) {(b)};

    % Exact heights y_s = 0.65 + 1.55 / (1 + 0.65*s) for s = 0,1,2,3,4:
    % y0 = 2.200, y1 = 1.589, y2 = 1.324, y3 = 1.175, y4 = 1.081
    % x_s = 0.35 + 1.18*s: 0.35, 1.53, 2.71, 3.89, 5.07

    % Column 0: [0.35, 1.53]
    \fill[NavyBlue!12] (0.35,0.65) rectangle (1.53,1.589);
    \fill[BrickRed!22] (0.35,1.589) rectangle (1.53,2.200);
    \draw[BrickRed!80!black, dashed] (0.35,1.324) rectangle (1.53,1.589);
    \draw[BrickRed!80!black, dashed] (0.35,1.175) rectangle (1.53,1.324);
    \draw[BrickRed!80!black, dashed] (0.35,1.081) rectangle (1.53,1.175);
    \draw[NavyBlue!75!black] (0.35,0.65) rectangle (1.53,2.200);

    % Column 1: [1.53, 2.71]
    \fill[NavyBlue!12] (1.53,0.65) rectangle (2.71,1.324);
    \fill[BrickRed!22] (1.53,1.324) rectangle (2.71,1.589);
    \draw[NavyBlue!75!black] (1.53,0.65) rectangle (2.71,1.589);

    % Column 2: [2.71, 3.89]
    \fill[NavyBlue!12] (2.71,0.65) rectangle (3.89,1.175);
    \fill[BrickRed!22] (2.71,1.175) rectangle (3.89,1.324);
    \draw[NavyBlue!75!black] (2.71,0.65) rectangle (3.89,1.324);

    % Column 3: [3.89, 5.07]
    \fill[NavyBlue!12] (3.89,0.65) rectangle (5.07,1.081);
    \fill[BrickRed!22] (3.89,1.081) rectangle (5.07,1.175);
    \draw[NavyBlue!75!black] (3.89,0.65) rectangle (5.07,1.175);

    % Horizontal telescoping arrows into leftmost column
    \draw[->, BrickRed] (1.53,1.456) -- (1.00,1.456);
    \draw[->, BrickRed] (2.71,1.250) -- (1.00,1.250);
    \draw[->, BrickRed] (3.89,1.128) -- (1.00,1.128);

    % Exact smooth curve passing through all rectangle corners
    \draw[very thick, domain=0:4.12, samples=80]
      plot ({0.35 + 1.18*\x}, {0.65 + 1.55/(1 + 0.65*\x)});

    % Axes
    \draw[->] (0.35,0.65) -- (5.50,0.65) node[right, font=\footnotesize] {$u$};
    \draw[->] (0.35,0.65) -- (0.35,2.38);

    % Curve label
    \node[anchor=west, font=\footnotesize] at (2.35,1.95) {$F(\rho_-/u)$};

    % Ticks on u-axis
    \draw[black!75] (0.35,0.65) -- (0.35,0.54);
    \node[anchor=north, font=\footnotesize] at (0.35,0.54) {$\lambda/N_j$};
    \draw[black!75] (1.53,0.65) -- (1.53,0.54);
    \node[anchor=north, font=\footnotesize] at (1.58,0.54) {$(\lambda{+}1)/N_j$};
    \draw[black!75] (5.07,0.65) -- (5.07,0.54);
    \node[anchor=north, font=\footnotesize] at (5.07,0.54) {$2\lambda/N_j$};
  \end{scope}
\end{tikzpicture}
\caption{Discretization of $(0,\infty)$: (a)~$J$ dyadic intervals tile $[\lambda/2^J,\lambda)$ on a logarithmic scale; (b)~the Riemann-sum excess on $[\lambda/N_j,2\lambda/N_j)$ telescopes into the leftmost strip of width $1/N_j$.}
\label{fig:discretization}
\end{figure}

Because $\rho_-$ acts on $k$ qubits with $\norm{\rho_-}_1\le1$, its nonzero eigenvalues can be as small as $2^{-k}$ in magnitude.
To cover all relevant scales with polynomially many sample points, we discretize $(0,\infty)$ on a dyadic grid (\Cref{fig:discretization}): for positive integers $J$ and $\lambda$, we partition $[\lambda/2^J,\lambda)$ into $J$ dyadic intervals $[\lambda/N_j,2\lambda/N_j)$ for $j\in[J]\coloneqq\{0,\ldots,J-1\}$ with $N_j\coloneqq2^{j+1}$, and divide each interval into $\lambda$ equal pieces of width $1/N_j$ with left endpoints at the \emph{cutoffs} $u=t/N_j$ ($\lambda\leq t<2\lambda$).
In each \emph{cutoff index} $(j,t)$, $j$ specifies the $(j+1)$-bit binary precision scale (step size $2^{-(j+1)}$) and $t$ indexes the $\lambda$ grid points within that dyadic interval.
With only $J\lambda$ cutoffs, we reach scales as small as $\lambda/2^J\ll2^{-k}$, yielding the Riemann-sum approximation
\[ \pi\norm{\rho_-}_1\approx\sum_{j\in[J]}\sum_{t=\lambda}^{2\lambda-1}\frac1{N_j}\,F\rbra*{\frac{N_j\rho_-}{t}}. \]

The three discretization errors match the three upper bounds $f(x)\leq\min\{\abs x,x^2,2\sqrt{\abs x}\}$:
\begin{itemize}[leftmargin=*]
    \item \parheading{Riemann sums.} By telescoping (\Cref{fig:discretization}b), the $j$-th interval's excess is at most $\frac1{N_j}F(N_j\rho_-/\lambda)$. Applying $f(x)\leq\abs x$ cancels $N_j$, bounding each interval's error by $\norm{\rho_-}_1/\lambda\le1/\lambda$ and the total error over all $J$ intervals by $J/\lambda$. 
    \item \emph{Right tail $[\lambda,\infty)$.} Every eigenvalue satisfies $\abs y\le1\ll u$ in this range, so $f(x)\leq x^2$ bounds the integral over $[\lambda,\infty)$ by $\norm{\rho_-}_2^2/\lambda\le1/\lambda$.
    \item \emph{Left tail $(0,\lambda/2^J)$.} Combining $f(x)\leq 2\sqrt{\abs x}$ with the Cauchy--Schwarz inequality over the at most $2^k$ nonzero eigenvalues of $\rho_-$ bounds this tail by $1/\lambda$ for $J=O\rbra{k+\log(1/\varepsilon)}$.
\end{itemize}
Together, these bounds give a total discretization error of at most $(J+2)/\lambda$. It thus suffices to evaluate each of the $J\lambda$ terms $\frac1{N_j}F(N_j\rho_-/t)$ to within $O(1/\lambda^2)$ additive error: the combined error is then $O(J/\lambda)$, which is at most $\varepsilon/2$ for a suitable choice of $\lambda=\Theta(J/\varepsilon)$ (\Cref{lemma:averaging-dyadic-cutoffs}).

\paragraph{Step~2: Dimension scaling via decoupling.}
Fix a cutoff index $(j,t)$ and write $N\coloneqq N_j$. For $z\in\binset$, let $\ket{\psi_z}\coloneqq Q_z\ket{0}^{\otimes m}$ and reshape $\ket{\psi_z}/\sqrt{2}$ into an amplitude matrix $X_z$ between the output register $\sfA$ and the discarded register $\sfR$.
Using a single-qubit register $\sfC$ as the control, we can prepare the unit vector $\vecop(X)$ for $X\coloneqq \rbra{X_0\ \ X_1}$. By construction,
\[ \rho_-= \rbra{X_0\ \ X_1} \begin{pmatrix}
    I_\sfR & 0\\ 0 & -I_\sfR
\end{pmatrix}
\begin{pmatrix}
    X_0^\dagger \\ X_1^\dagger
\end{pmatrix}=X\PauliZ X^\dagger, 
\quad\text{where } X_z \coloneqq \frac{1}{\sqrt{2}}\vecop^{-1}(\ket{\psi_z}) \text{ for } z\in\binset. \]

Even when $N$ is much smaller than the dimensions of $X$, we seek a quantum circuit preparing the normalized quantum state $\vecop(Y)/\sqrt{d}$ for a $d\times d$ matrix $Y$ (hence $\norm{Y}_2^2=d$) such that
\begin{equation}
    \label{eq:decoupling-bound}
    \abs*{ \frac{1}{d} F\rbra*{\frac{Y\PauliZ Y^\dagger}{t}} - \frac{1}{N}F\rbra*{ \frac{N\rho_-}{t} } } \leq O\rbra*{\frac{1}{\lambda^2}}.
\end{equation}

For convenience, we choose $d$ to be a multiple of $N$ and pad $X$ with zeros to obtain a square matrix of dimension $\dim(X)\coloneqq\max\{2^k,2^{m-k+1}\}$, preserving $\norm{X}_2^2=1$ and $X\PauliZ X^\dagger=\rho_-$.
A naive \emph{dimension-scaling} approach sets $Y=c\,(X\otimes I_r)$ for $c>0$ and an integer $r\ge1$.
Since $F(A\otimes I_r)=r\,F(A)$, \Cref{eq:decoupling-bound} holds with zero error under the following conditions:
\begin{enumerate}[label=(\roman*), leftmargin=*, itemsep=0.2em]
    \item $\dim(X)\cdot r\leq d$ so that $Y$ fits inside a $d\times d$ matrix; 
    \item $\norm{Y}_2^2=c^2\Tr\rbra[\big]{X^\dagger X\otimes I_r}=c^2r=d$;
    \item $c^2=N$ so that $\displaystyle\frac{1}{d}F\rbra[\bigg]{\frac{Y\PauliZ Y^\dagger}{t}} = \frac{r}{d} F\rbra[\bigg]{\frac{c^2\rho_-}{t}} = \frac{1}{c^2} F\rbra[\bigg]{\frac{c^2\rho_-}{t}}$ matches $\displaystyle\frac{1}{N}F\rbra[\bigg]{\frac{N\rho_-}{t}}$.
\end{enumerate}

When $\dim(X)\leq N$, these conditions admit the exact solution $c=\sqrt N$ and $r=d/N$.\footnote{Equivalently, we pad $X$ with zeros to size $N\times N$ and set $Y=\sqrt{N} (X\otimes I_{d/N})$.} 
When $N<\dim(X)$, however, conditions~(i) and~(ii) force $c^2=d/r\ge\dim(X)>N$, contradicting~(iii). We must therefore seek an approximate solution.
What makes an approximation possible is that $\rho_-$ has few large eigenvalues: since $\norm{\rho_-}_1\le1$, fewer than $N$ eigenvalues satisfy $\abs y>1/N$, while the contributions of the remaining eigenvalues to $\frac{1}{N}F(N\rho_-/t)$ decay quadratically by $f(x)\leq x^2$ and sum to at most $N\sum_{\abs y\le1/N}y^2/t^2\le1/t^2\le1/\lambda^2$. An effective dimension $N$ would thus already suffice in an eigenbasis of $\rho_-$. Since the circuit has no access to that eigenbasis, we instead achieve this dimension reduction approximately via decoupling.

\vspace{1em}
Specifically, for $N<\dim(X)$, we pad both $\sfA$ and $\sfR$ to $q$ qubits each, with dimension $\din=2^q\geq N/2$. We apply the same isometry $V$ separately to $\sfA$ and $\sfR$, obtaining output registers $(\sfA_1,\sfA_2)$ and $(\sfR_1,\sfR_2)$, respectively, each pair having dimensions $NL/2$ and $L$, where $L$ is a power of two satisfying $\log L=O(q^2)$. 
We set $d\coloneqq NL^2$ and define 
\[ \frac{\vecop(Y)}{\sqrt{d}} \coloneqq (V_{\sfA}\otimes V_{\sfR}\otimes I_{\sfC})\vecop(X), \quad\text{where } \vecop(X)=\frac{1}{\sqrt{2}}\rbra*{\ket{0}_\sfC\ket{\psi_0}_{\sfA\sfR}+\ket{1}_\sfC\ket{\psi_1}_{\sfA\sfR}}. \]

\begin{figure}[ht]
\centering
\begin{tikzpicture}[>=stealth, font=\small]
  % Input state box vec(X)
  \fill[black!5, rounded corners=2pt] (0.00,0.28) rectangle (1.32,3.56);
  \draw[black!75, rounded corners=2pt] (0.00,0.28) rectangle (1.32,3.56);
  \node[font=\small] at (0.66,1.92) {$\vecop(X)$};

  % Wires A, R leaving vec(X)
  \draw[thick, black!80] (1.32,2.98) -- (2.18,2.98);
  \node[anchor=south, font=\footnotesize] at (1.75,3.00) {$\sfA$};
  \node[anchor=north, font=\scriptsize, black!70] at (1.75,2.96) {$\din$};

  \draw[thick, black!80] (1.32,1.66) -- (2.18,1.66);
  \node[anchor=south, font=\footnotesize] at (1.75,1.68) {$\sfR$};
  \node[anchor=north, font=\scriptsize, black!70] at (1.75,1.64) {$\din$};

  % V_A box
  \fill[NavyBlue!12, rounded corners=2pt] (2.18,2.50) rectangle (2.94,3.46);
  \draw[NavyBlue!80!black, thick, rounded corners=2pt] (2.18,2.50) rectangle (2.94,3.46);
  \node[font=\small] at (2.56,2.98) {$V_{\sfA}$};

  % V_R box
  \fill[NavyBlue!12, rounded corners=2pt] (2.18,1.18) rectangle (2.94,2.14);
  \draw[NavyBlue!80!black, thick, rounded corners=2pt] (2.18,1.18) rectangle (2.94,2.14);
  \node[font=\small] at (2.56,1.66) {$V_{\sfR}$};

  % Traced-out wires drawn first (BrickRed)
  \draw[->, thick, BrickRed!75!black]
    (2.94,2.72) -- (3.88,2.72) to[out=0, in=180] (5.60,1.72);
  \node[anchor=south, font=\footnotesize, BrickRed!80!black] at (3.40,2.74) {$\sfA_2$};

  \draw[->, thick, BrickRed!75!black]
    (2.94,1.92) -- (3.88,1.92) to[out=0, in=180] (5.60,1.13);
  \node[anchor=south, font=\footnotesize, BrickRed!80!black] at (3.40,1.94) {$\sfR_1$};

  \draw[->, thick, BrickRed!75!black] (1.32,0.54) -- (5.60,0.54);
  \node[anchor=south, font=\footnotesize, BrickRed!80!black] at (1.75,0.56) {$\sfC$};
  \node[anchor=north, font=\scriptsize, black!70] at (1.75,0.52) {$2$};

  % Kept wires drawn on top (NavyBlue, with white halo on crossing)
  \draw[->, thick, NavyBlue!85!black] (2.94,3.24) -- (5.60,3.24);
  \node[anchor=south, font=\footnotesize, NavyBlue!85!black] at (3.40,3.26) {$\sfA_1$};

  \draw[->, thick, NavyBlue!85!black, preaction={draw=white, line width=3.5pt}]
    (2.94,1.40) -- (3.88,1.40) to[out=0, in=180] (5.60,2.54);
  \node[anchor=north, font=\footnotesize, NavyBlue!85!black] at (3.40,1.38) {$\sfR_2$};

  % Right top box: Rows of Y (kept)
  \fill[NavyBlue!7, rounded corners=2pt] (5.68,2.22) rectangle (12.35,3.56);
  \draw[NavyBlue!75!black, rounded corners=2pt] (5.68,2.22) rectangle (12.35,3.56);
  \node[anchor=west, font=\footnotesize] at (5.84,3.24)
    {$\sfA_1\,(NL/2)$: $\Phi_{\sfA}$ preserves spectrum ($\times L$)};
  \node[anchor=west, font=\footnotesize] at (5.84,2.54)
    {$\sfR_2\,(L)$: $\Psi_{\sfR}$ decouples to $\otimes I_L/L$ ($\times L$)};
  \node[font=\footnotesize\bfseries, NavyBlue!85!black, align=center] at (13.78,2.89)
    {Rows of $Y$\\[-1pt](kept)\\[1pt]\normalfont\scriptsize\color{black!75}dim $NL^2/2=d/2$};

  % Right bottom box: Columns of Y (traced out)
  \fill[BrickRed!6, rounded corners=2pt] (5.68,0.22) rectangle (12.35,2.04);
  \draw[BrickRed!70!black, dashed, rounded corners=2pt] (5.68,0.22) rectangle (12.35,2.04);
  \node[anchor=west, font=\footnotesize] at (5.84,1.72)
    {$\sfA_2\,(L)$: traced out $\Rightarrow$ induces $\Phi_{\sfA}$ on $\sfA_1$};
  \node[anchor=west, font=\footnotesize] at (5.84,1.13)
    {$\sfR_1\,(NL/2)$: traced out $\Rightarrow$ induces $\Psi_{\sfR}$ on $\sfR_2$};
  \node[anchor=west, font=\footnotesize] at (5.84,0.54)
    {$\sfC\,(2)$: traced out with sign $\PauliZ$};
  \node[font=\footnotesize\bfseries, BrickRed!80!black, align=center] at (13.78,1.13)
    {Columns of $Y$\\[-1pt](traced out)\\[1pt]\normalfont\scriptsize\color{black!75}dim $NL^2=d$};
\end{tikzpicture}
\caption{Cross-wiring of $V_{\sfA}$ and $V_{\sfR}$ to construct $Y$ and induce $\Phi_{\sfA}\otimes\Psi_{\sfR}$ in Step~2.}
\label{fig:decoupling}
\end{figure}
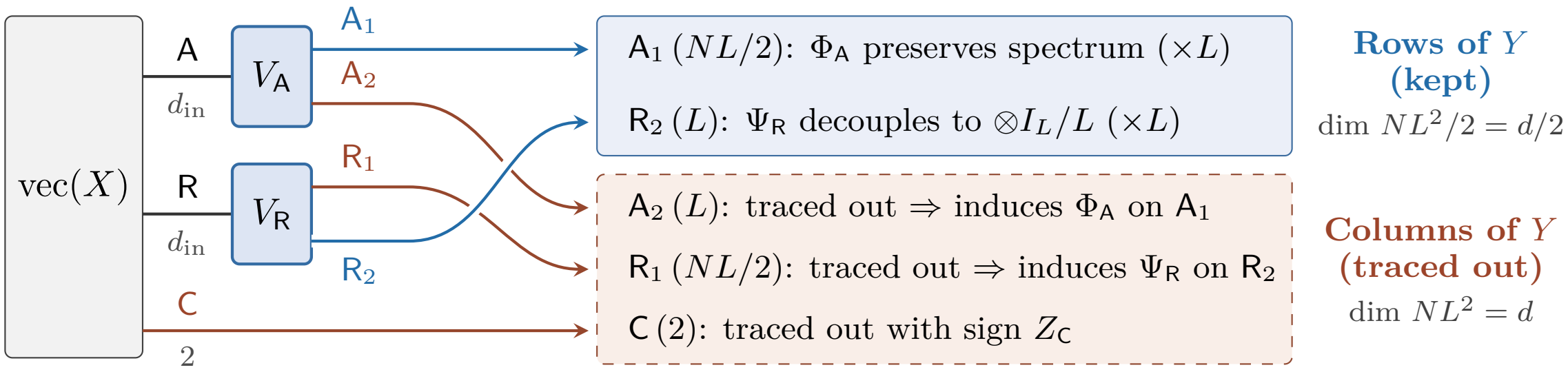

We cross-wire the outputs so that $(\sfA_1,\sfR_2)$ index the rows of $Y$ (zero-padded to dimension $d$) while $(\sfC,\sfA_2,\sfR_1)$ index its columns (\Cref{fig:decoupling}).
Since $V$ is isometric, $\norm{Y}_2^2=d\norm{X}_2^2=d$.
Forming $B\coloneqq Y\PauliZ Y^\dagger/t$ amounts to tracing out the column registers $(\sfC,\sfA_2,\sfR_1)$ of $\vecop(Y)\vecop(Y)^\dagger/t$ with signs determined by $\PauliZ$.
Tracing out $\sfC$ first leaves $L^2(V_{\sfA}\otimes V_{\sfR})\,\Theta\,(V_{\sfA}^\dagger\otimes V_{\sfR}^\dagger)$, where $\Theta\coloneqq\frac{N}{2t}(\ketbra{\psi_0}{\psi_0}-\ketbra{\psi_1}{\psi_1})$ is Hermitian with $\Tr_{\sfR}(\Theta)=\frac{N}{t}\rho_-$.
Subsequently tracing out $\sfA_2$ and $\sfR_1$ is equivalent to applying $\Phi_{\sfA}(\cdot)\coloneqq\Tr_{\sfA_2}(V_{\sfA}(\cdot)V_{\sfA}^\dagger)$ and $\Psi_{\sfR}(\cdot)\coloneqq\Tr_{\sfR_1}(V_{\sfR}(\cdot)V_{\sfR}^\dagger)$ directly to $\Theta$:
\begin{equation}
    \label{eq:dimension-scaling}
    B = L^2\Tr_{\sfA_2,\sfR_1}\rbra*{(V_{\sfA}\otimes V_{\sfR})\,\Theta\,(V_{\sfA}^\dagger\otimes V_{\sfR}^\dagger)}
 = L^2(\Phi_{\sfA}\otimes\Psi_{\sfR})(\Theta).
\end{equation}

We design $V$ with a single \emph{decoupling} property: discarding its $(NL/2)$-dimensional output approximately decouples its $L$-dimensional output from any correlated reference system and leaves it nearly maximally mixed, i.e., $\Psi_{\sfR}(\cdot)\approx\Tr_{\sfR}(\cdot)\otimes I_{\sfR_2}/L$ (and likewise for $\Psi_{\sfA}(\cdot)\coloneqq\Tr_{\sfA_1}(V_{\sfA}(\cdot)V_{\sfA}^\dagger)$). This property yields \Cref{eq:decoupling-bound}, namely $F(B)\approx L^2F(N\rho_-/t)$, in two steps:
\begin{itemize}[leftmargin=*, itemsep=0.2em]
    \item \emph{Direct decoupling on $\sfR$.} Applying this approximation on $\sfR$ to $B$ in \Cref{eq:dimension-scaling} gives
    \[ B \approx L\,\Phi_{\sfA}\rbra*{\Tr_{\sfR}(\Theta)}\otimes I_{\sfR_2} = L\,\Phi_{\sfA}\rbra[\bigg]{\frac{N\rho_-}{t}}\otimes I_{\sfR_2}, \]
    which pulls out the first factor of $L$, giving $F(B)\approx L\,F\rbra[\big]{L\Phi_{\sfA}(N\rho_-/t)}$.
    \item \emph{Spectrum preservation on $\sfA$ via Schmidt decomposition.} For any positive semidefinite matrix $P$ on $\sfA$, introduce an auxiliary reference register $\sfE$ and let $\ket\varphi$ be a purifying vector of $P$ on $\sfA\sfE$ (so $\Tr_{\sfE}(\ketbra\varphi\varphi)=P$, which shares the same nonzero spectrum as $\Tr_{\sfA}(\ketbra\varphi\varphi)$). Applying $V_{\sfA}\otimes I_{\sfE}$ yields a bipartite vector across the cut $\sfA_1\mid\sfA_2\sfE$ whose marginals $\Phi_{\sfA}(P)$ and $\Psi_{\sfA}(\ketbra\varphi\varphi)$ share the same nonzero spectrum by the Schmidt decomposition. Since $\Psi_{\sfA}(\ketbra\varphi\varphi)\approx(I_{\sfA_2}/L)\otimes\Tr_{\sfA}(\ketbra\varphi\varphi)$ and the latter has the nonzero spectrum of $P/L$ repeated $L$ times, $L\Phi_{\sfA}(P)$ has approximately the same nonzero spectrum as $P\otimes I_L$. Splitting the Hermitian matrix $N\rho_-/t$ into its orthogonal positive and negative parts allows us to extend the argument and pull out the second factor of $L$, giving $F\rbra[\big]{L\Phi_{\sfA}(N\rho_-/t)}\approx L\,F(N\rho_-/t)$.
\end{itemize}

We explicitly implement such a decoupling isometry $V$ via an $O(q^2)$-gate \emph{subset-controlled addition} circuit (\Cref{def:subset-controlled-addition}), which achieves optimal Hilbert--Schmidt decoupling error (\Cref{lemma:decoupling}). Using the convexity of $x^2\pm f(x)$ to control changes in $F$ via changes in squared Hilbert--Schmidt norms, the quantitative analysis in \Cref{lemma:dimension-scaling} establishes \Cref{eq:decoupling-bound}. 

\paragraph{Step~3: Schur complement and noise perturbation.}
From Step~2, we have a quantum circuit preparing the quantum state $\vecop(Y)/\sqrt{d}$, where $Y$ satisfies $\norm{Y}_2^2=d$ and \Cref{eq:decoupling-bound}. It remains to evaluate $\frac{1}{d}F(B)$ for $B=Y\PauliZ Y^\dagger/t$ to within $O(1/\lambda^2)$. 
Directly tracing out the columns of $\vecop(Y)\vecop(Y)^\dagger$ yields the unsigned product $YY^\dagger$ rather than the signed product $B$. 
Moreover, to connect with \Cref{eq:QED-side-insight}, we need to realize $F(B)=\ln\det(I_d+B^2)$ inside $\ln\det(MM^\dagger)$ for a matrix $M$ built linearly from $Y$ and $Y^\dagger$. 

To this end, we use the Schur complement to encode matrix multiplication in the determinant of a linear block construction (see, e.g.,~\cite[Section~0.8.5]{HJ13}). Specifically, placing scaled copies of $Y$ and $\PauliZ Y^\dagger$ in opposite off-diagonal blocks of the $2d\times 2d$ matrix
\[
 M \coloneqq \begin{pmatrix}\lambda I_d & \sqrt{\lambda}\,Y\\ \ii\sqrt{\lambda}\,\PauliZ Y^\dagger & tI_d\end{pmatrix}
\]
achieves both goals simultaneously (\Cref{lemma:schur}):
\begin{itemize}[leftmargin=*, itemsep=0.2em]
    \item \emph{Exact log-determinant via the Schur complement.} Taking the Schur complement with respect to the lower-right block $tI_d$ yields $M/(tI_d) = \lambda I_d - (\sqrt{\lambda}\,Y)(tI_d)^{-1}(\ii\sqrt{\lambda}\,\PauliZ Y^\dagger) = \lambda(I_d - \ii B)$, so $\det M = (\lambda t)^d\det(I_d-\ii B)$. Because $B$ is Hermitian, all eigenvalues of $I_d-\ii B$ are nonzero (hence $M$ is invertible) and $\abs{\det(I_d-\ii B)}^2=\det(I_d+B^2)$, giving the exact identity
    \begin{equation}
        \label{eq:log-determinant-identity}
        \ln\det(MM^\dagger) = \ln\abs{\det M}^2 = 2d\ln(\lambda t) + F(B).
    \end{equation}
    \item \emph{Making \Cref{eq:QED-side-insight} quantitative via noise perturbation.} We bound the approximation error in \Cref{eq:QED-side-insight} as follows, where the first two lines follow from applying Klein's inequality (cf.~\cite[Theorem~2.11]{Car10}) for $h(x)=x\ln x$ to $MM^\dagger$ and $MM^\dagger+I_{2d}$ in both orders: 
    \begin{subequations}
    \label{eq:approx-error-bound}
    \begin{align}
        0 &\leq \S(MM^\dagger) - \S(MM^\dagger+I_{2d}) - 2d - \ln\det(MM^\dagger) \\
        &\leq \ln\det\rbra{I_{2d}+(MM^\dagger)^{-1}} \\
        &= \sum\nolimits_{i=1}^{2d} f(1/s_i(M)) \leq O\rbra*{\frac{d}{\lambda^2}}.
    \end{align}
    \end{subequations}
    To establish the last inequality, we control the small singular values of $M$. Left-multiplying $M$ by the unitary $U\coloneqq\mathrm{diag}(I_d,\ii\PauliZ)$ cancels both off-diagonal blocks and the lower-right block in the Hermitian part of $UM$, giving $(UM+(UM)^\dagger)/2=\lambda I_d\oplus 0$. Together with $t\ge\lambda$ and $\norm{Y}_2^2=d$, this identity prevents $M$ from having many small singular values.
\end{itemize}

Combining \Cref{eq:log-determinant-identity,eq:approx-error-bound} yields the single-cutoff approximation bound
    \begin{equation}
    \label{eq:schur-bound}
        0 \leq \frac{\S(MM^\dagger)-\S(MM^\dagger+I_{2d})}{d} - 2 - 2\ln(\lambda t) - \frac{1}{d}F(B) \leq O\rbra*{\frac{1}{\lambda^2}}.
    \end{equation}

\paragraph{Step~4: Circuit implementation via \QED{}.}
Importantly, $M$ is built linearly from $I_d$, $Y$, and $\ii\PauliZ Y^\dagger$, and its squared Frobenius norm $\norm{M}_2^2=(\lambda^2+t^2+2\lambda)d$ depends only on $\norm{Y}_2^2=d$ rather than on the states $\rho_0$ and $\rho_1$.
Since summing \Cref{eq:decoupling-bound,eq:schur-bound} over all $J\lambda$ cutoffs approximates $\pi\norm{\rho_-}_1$ to within $\varepsilon/2$ up to the known constants $2+2\ln(\lambda t)$ (\Cref{lemma:averaging-dyadic-cutoffs}), it remains only to realize each term $\frac{1}{d}\rbra[\big]{\S(MM^\dagger)-\S(MM^\dagger+I_{2d})}$ via quantum circuits and combine the cutoffs into a \QED{} instance. We proceed in two parts:
\begin{itemize}[leftmargin=*, itemsep=0.2em]
    \item \emph{Single-cutoff circuit pair via equal-weight LCU.} For any cutoff index $(j,t)$, we construct a pair of trace-preserving quantum circuits whose output states have the following exact entropy difference (\Cref{lemma:quantum-circuits-implementation}), where the equality follows from $\S(I_{2d})=0$:
    \[ \frac{1}{16\lambda^2 d}\rbra[\big]{\S(MM^\dagger)-\S(MM^\dagger+I_{2d})} = \frac{1}{16\lambda^2 d}\rbra[\big]{\S(MM^\dagger\oplus I_{2d})-\S(MM^\dagger+I_{2d})}. \]
    We consider $MM^\dagger\oplus I_{2d}$ instead of $MM^\dagger$ because $\Tr(MM^\dagger\oplus I_{2d})=\Tr(MM^\dagger+I_{2d})$, thus avoiding mismatched normalization terms $\ln\Tr(\cdot)$. Choosing $\lambda$ to be a power of four makes every block weight of $M$ an integer, while $\ii\vecop(\PauliZ Y^\dagger)/\sqrt{d}$ is prepared via circuit conjugation and register swapping. 
    A standard equal-weight linear combination of $4\lambda$ unitaries~\cite{CKS17} then prepares a pure state whose flagged success component is 
    \[\frac{1}{4\lambda\sqrt{d}}\rbra*{\vecop(M)\otimes\ket{0}_{\sfT} + \vecop(I_{2d})\otimes\ket{1}_{\sfT}},\] 
    where $\sfT$ is a single-qubit tag register and the success probability is $p_\lambda(t)$. To bypass postselection, we trace out the column register while routing the failure component to an orthogonal state. The two circuits differ in whether they dephase or discard $\sfT$. Because both circuits assign the same weight $1-p_\lambda(t)$ to the failure state and the same scaling factor $1/(16\lambda^2 d)$ to the equal-trace success blocks, the failure and normalization contributions to the entropy cancel identically. 
    \item \emph{Combining all $J\lambda$ cutoffs with a reference pair.} To cancel the constants $2+2\ln(\lambda t)$ and convert the \QSD{} promise into the \QED{} promise, we choose a dyadic number $\tau\approx(a+b)/2$ and construct a simple reference pair of circuits whose output states have exact trace distance $\tau$. We then take the tensor product, over all $J\lambda$ cutoffs, of the single-cutoff circuit pairs for $(\rho_0,\rho_1)$ and the swapped (opposite-sign) pairs for the reference states. By additivity of entropy, the resulting circuits $(Q'_0,Q'_1)$ have output states $(\rho'_0,\rho'_1)$ satisfying
    \begin{equation}\label{eq:qed-gap}
        \abs[\Big]{16\lambda^2\rbra*{\S(\rho'_0)-\S(\rho'_1)} - \pi\rbra[\Big]{\norm{\rho_-}_1 - \tau}} < \varepsilon.
    \end{equation}
\end{itemize}

Choosing $\varepsilon$ to be a sufficiently small dyadic fraction of $a-b$ ensures via \Cref{eq:qed-gap} that $\S(\rho'_0)-\S(\rho'_1)$ has the required sign and magnitude 
\[ g = \Omega\rbra*{\frac{\varepsilon}{\lambda^2}} = \Omega\rbra*{\frac{(a-b)^3}{(k+\log(2/(a-b)))^2}} \geq \frac{1}{\poly(n)}, \] 
completing the deterministic Karp reduction from $\QSD[a,b]$ to $\QED[g]$ (\Cref{subsec:proof-main-theorem}).

\section{Preliminaries}
\label{sec:preliminaries}

We assume that the reader has basic knowledge of quantum information and computation. The textbook~\cite{NC10} provides a good starting point.
Throughout the paper, $\log$ denotes the base-$2$ logarithm, while $\ln$ denotes the natural logarithm, with the convention $0\ln 0\coloneqq 0$. For all positive integers $n$, we write $[n]\coloneqq\{0,1,\ldots,n-1\}$. 

\subsection{Linear-algebraic facts and the log-determinant kernel}\label{sec:facts}

We adopt the following notation from linear algebra: 
\begin{itemize}[leftmargin=*, itemsep=0.2em]
    \item For an unnormalized pure state $\ket{\psi}$, we write $\norm{\ket{\psi}}\coloneqq \sqrt{\innerprod{\psi}{\psi}}$ for its Euclidean norm. 
    \item For a square matrix $A$, we write $\norm{A}_1\coloneqq\Tr(\abs{A})$ for the trace norm and $\norm{A}_2\coloneqq \sqrt{\Tr(A^\dagger A)}$ for the Hilbert--Schmidt norm, where $\abs{A}\coloneqq (A^\dagger A)^{1/2}$. Note that $\norm{A}_2 \leq \norm{A}_1$. We also use $s_1(A)\geq s_2(A)\geq \cdots$ to denote its singular values. 
    \item \emph{Vectorization}. For a matrix $A$ whose rows and columns are indexed by computational basis states of registers $\sfI$ and $\sfI'$, respectively, we define $\vecop(A)\coloneqq \sum_{x\in\supp(\sfI),y\in\supp(\sfI')} A_{x,y} \ket{x}\ket{y}$. Tracing out the register $\sfI'$ from $\vecop(A)\vecop(A)^\dagger$ gives $AA^\dagger$.
    \item For a linear map $\Phi$ on matrices, we write $\norm{\Phi}_{2\to 2}\coloneqq\sup_{A \ne 0} \frac{\norm{\Phi(A)}_2}{\norm{A}_2}$ for the induced Hilbert--Schmidt norm. 
\end{itemize}

We also need the following two standard facts from matrix analysis:

\begin{lemma}[Schur's determinant formula, adapted from~{\cite[Section~0.8.5]{HJ13}}]
    \label{lemma:Schur-determinant}
    Let $M=\rbra*{\begin{smallmatrix}M_{11}&M_{12}\\ M_{21}&M_{22}\end{smallmatrix}}$ be a complex block matrix with square diagonal blocks and invertible $M_{22}$. Writing $M/M_{22}$ for the Schur complement of $M_{22}$ in $M$, we have
    \[ \det M=\det M_{22}\cdot\det(M/M_{22}), \quad\text{where } M/M_{22}\coloneqq M_{11}-M_{12}M_{22}^{-1}M_{21}. \]
\end{lemma}

\begin{lemma}[Klein's inequality, adapted from~{\cite[Theorem~2.11]{Car10}}]
    \label{lemma:Klein-inequality}
    Let $A$ and $C$ be Hermitian matrices of the same dimension, and let $f\colon\mathbb R\to\mathbb R$ be a differentiable convex function. Then
    \[ \Tr(f(C))-\Tr(f(A))\ge\Tr\rbra*{(C-A)\,f'(A)} . \]
    For positive definite matrices $A$ and $C$, it suffices that $f$ be differentiable and convex on $(0,\infty)$.
\end{lemma}

Finally, we need the following properties of the log-determinant kernel: 
\begin{lemma}[The log-determinant kernel]
    \label{lemma:log-determinant-kernel}
    For $y\in\bbR$, let $f(y)\coloneqq\ln(1+y^2)$ and $f_\pm(y)\coloneqq y^2\pm f(y)$. For a square matrix $A$, define $F(A)\coloneqq\sum_{i=1}^{\rank(A)} f(s_i(A))=\ln\det(I+A^\dagger A)$, so that $F(A)=\Tr(f(A))$ whenever $A$ is Hermitian. Then, the following statements hold: 
    \begin{enumerate}[label=(\arabic*),leftmargin=*]
        \item\label{item:integral} For every square matrix $A$, $\displaystyle \smash{\int_0^\infty F\rbra[\bigg]{\frac{A}{u}}}\,\dd u = \pi\norm{A}_1$.
        \item\label{item:bounds} The even function $f$ is nondecreasing on $[0,\infty)$ and satisfies $0\leq f(y)\leq \min\cbra{y^2,\abs y,2\sqrt{\abs y}}$. Moreover, the even functions $f_+$ and $f_-$ are convex on $\bbR$ and nondecreasing on $[0,\infty)$.
    \end{enumerate}
\end{lemma}

\begin{proof}
For \ref{item:integral}, whenever $y\neq 0$, integration by parts gives
\[ \int_0^\infty\ln\rbra*{1+\frac{y^2}{u^2}}\dd u=\sbra*{u\ln\rbra*{1+\frac{y^2}{u^2}}}_0^\infty+\int_0^\infty\frac{2y^2}{u^2+y^2}\,\dd u=\pi\abs y, \]
as the boundary term vanishes at both ends. The identity holds trivially for $y=0$. Summing over the singular values of $A$ then proves the matrix identity.

For \ref{item:bounds}, direct differentiation gives $f'(y)=2y/(1+y^2)$ and $f''(y)=2(1-y^2)/(1+y^2)^2\in[-2,2]$, so $f_\pm''(y)=2\pm f''(y)\ge0$. Consequently, the even functions $f_+$ and $f_-$ are convex on $\mathbb R$, and since $f'_\pm(0)=0$, both are nondecreasing on $[0,\infty)$. 
Furthermore, for $y\geq 0$, we have $0\leq f'(y)\leq\min\cbra{2y,1}$, so $f$ is nondecreasing on $[0,\infty)$. Integrating from $0$ to $\abs{y}$ and using the evenness of $f$ gives $0\leq f(y)\leq\min\cbra{y^2,\abs{y}}$. Finally, $1+y^2\le(1+\abs y)^2$ gives $f(y)\le2\ln(1+\abs y)$, and integrating $2/(1+x)\le1/\sqrt x$ (since $1+x\ge2\sqrt x$) over $(0,\abs y]$ yields $2\ln(1+\abs y)\le2\sqrt{\abs y}$.
\end{proof}

It is noteworthy that \Cref{lemma:log-determinant-kernel}\ref{item:integral} is a logarithmic form of Coulson's integral formula~\cite{Coulson40} and, in the Hermitian case, is used to estimate the trace distance in~\cite[Section~3.1]{Pat26}. Related trace-norm formulas appear in~\cite[Theorem~3]{Gho22}.

\subsection{Information-theoretic measures and closeness testing problems}

For quantum states $\rho_0$ and $\rho_1$, we use the following information-theoretic measures:
\begin{itemize}[leftmargin=*, itemsep=0.2em]
    \item \emph{Trace distance}. $\td(\rho_0,\rho_1)\coloneqq \frac{1}{2}\Tr(\abs{\rho_0-\rho_1})=\frac{1}{2}\norm{\rho_0-\rho_1}_1$. 
    \item \emph{von Neumann entropy}. $\S(\rho)\coloneqq-\Tr(\rho\ln\rho)$. For convenience, we extend $\S(\cdot)$ to unnormalized positive semidefinite matrices $\omega$, so that $\S(a\omega)=a\S(\omega)-a\Tr(\omega)\ln a$ for all $a>0$.
\end{itemize}

We next recall two quantum state testing problems based on these measures: 
\begin{definition}[Quantum state distinguishability and entropy difference, adapted from~{\cite{Watrous02,BASTS10}}]
    \label{def:promise-problems}
    Let $Q_0$ and $Q_1$ be polynomial-size quantum circuits on $m$ qubits in the registers $(\sfA,\sfR)$, where $\sfA$ is the $k$-qubit output register. We take $n\coloneqq k$ as  the size parameter. For each $z\in\binset$, let $\rho_z$ denote the quantum state obtained by running $Q_z$ on $\ket{0}^{\otimes m}$ and tracing out non-output qubits. Let $a(n)$, $b(n)$, and $g(n)$ be efficiently computable functions such that $0\leq b(n)<a(n)\leq 1$ and $g(n)>0$. We define the following promise problems: 
    \begin{description}
        \item[Quantum State Distinguishability.] $\QSD[a,b]$ asks whether $\td(\rho_0,\rho_1)$ is at least $a(n)$ for \emph{yes} instances or at most $b(n)$ for \emph{no} instances. 
        \item[Quantum Entropy Difference.] $\QED[g]$ asks whether $\S(\rho_0)-\S(\rho_1)$ is at least $g(n)$ for \emph{yes} instances or at most $-g(n)$ for \emph{no} instances. 
    \end{description}
\end{definition}

\begin{remark}[Exact gateset conventions]
    For exact implementation, we further restrict the state-preparation circuits in \Cref{def:promise-problems} to be explicit polynomial-size unitary circuits over the gateset $\{H,T,\CNOT\}$. Following~\cite{GS13}, the controlled versions of $H$, $T$, and \CNOT{} have entries in $\bbZ[1/\sqrt{2},\ii]$, so each has an exact constant-size implementation over the same gateset with at most one clean ancillary qubit. The entrywise complex conjugate $\overline{Q}$ of a circuit $Q$ is obtained by replacing each $T$ gate by $T^7$. 
\end{remark}

We also need the amplitude-matrix representation of state-preparation circuits:
\begin{fact}[Amplitude-matrix representation and preparation]\label{fact:amplitude}
Let $Q_0$ and $Q_1$ be circuits as in \Cref{def:promise-problems}, and let $\ket{\psi_z}\coloneqq Q_z\ket{0}^{\otimes m}$ for $z\in\binset$.
Define the \emph{amplitude matrices} $X_z\coloneqq\frac{1}{\sqrt{2}}\,\vecop^{-1}\rbra{\ket{\psi_z}}$ with rows indexed by $\sfA$ and columns by $\sfR$, and $X\coloneqq\rbra{X_0\ \ X_1}$ with columns indexed by $(\sfC,\sfR)$, where $\sfC$ is a single-qubit register.
Let $\rho_-\coloneqq(\rho_0-\rho_1)/2$ and let $\PauliZ$ denote the Pauli $Z$ on $\sfC$. Then, the following holds:
\begin{enumerate}[label=(\arabic*), leftmargin=*, itemsep=0.2em]
    \item\label{thmitem:amplitude-rep} $X_zX_z^\dagger=\rho_z/2$ for $z\in\binset$, and hence $\rho_-=X\PauliZ X^\dagger$.
    \item\label{thmitem:amplitude-prep} For the quantum circuit $Q\coloneqq\rbra[\big]{\sum_{z\in\binset}\ketbra{z}{z}_{\sfC}\otimes Q_z}\rbra{H_{\sfC}\otimes I_{\sfA\sfR}}$, we have
    \[ Q\ket{0}_{\sfC}\ket{0}^{\otimes m}_{\sfA\sfR}=\vecop(X) 
    \quad\text{and}\quad
    \overline{Q}\ket{0}_{\sfC}\ket{0}^{\otimes m}_{\sfA\sfR}=\vecop(\overline{X}). \]
\end{enumerate}
\end{fact}

\begin{proof}
For~\ref{thmitem:amplitude-rep}, tracing out $\sfR$ from $\ketbra{\psi_z}{\psi_z}=2\,\vecop(X_z)\vecop(X_z)^\dagger$ gives $\rho_z=2X_zX_z^\dagger$, and thus $\rho_-=X_0X_0^\dagger-X_1X_1^\dagger=X\PauliZ X^\dagger$.
For~\ref{thmitem:amplitude-prep}, the circuit outputs $\frac{1}{\sqrt{2}}\rbra{\ket{0}_{\sfC}\ket{\psi_0}_{\sfA\sfR}+\ket{1}_{\sfC}\ket{\psi_1}_{\sfA\sfR}}=\vecop(X)$. Since both $H$ and $\ket{0}^{\otimes m}$ are real, replacing each $Q_z$ with $\overline{Q_z}$ prepares $\vecop(\overline{X})$.
\end{proof}

By~\cite[Section~5]{BASTS10}, $\QED[\ln{2}]\in\QSZK$. The \QSZK{} containment extends directly to $g(n)\geq 1/\poly(n)$, as stated in~\cite[Theorem~2.20]{Liu23} and~\cite[Lemma~4.9]{HL26}:

\begin{lemma}[\QED{} is in \QSZK{}, adapted from~{\cite[Section~5]{BASTS10}}]\label{lemma:QED-in-QSZK}
Let $g(n)$ be an efficiently computable positive function. Then $\QED[g]\in\QSZK$ whenever $g(n)\geq 1/\!\poly(n)$. 
\end{lemma}

%%%%%%%%%%%%%%%%%%%%%%%%%%%%%%%%%%%%%%%%%%%%%%%%%%%%%%%%%%%%%%%%%%
\section{From a single cutoff to a quantum entropy difference}\label{sec:one-scale}

This section establishes the two single-cutoff approximations of the global grid parameters: \Cref{sec:dimension-scaling} constructs a matrix $Y$ from the purifications via decoupling so that $\frac{1}{d}F(Y\PauliZ Y^\dagger/t)\approx\frac{1}{N}F(N\rho_-/t)$ (Step~2; \Cref{lemma:dimension-scaling}), and \Cref{subsec:Schur-complement} estimates $F(Y\PauliZ Y^\dagger/t)$ from a quantum entropy difference via a Schur complement and noise perturbation (Step~3; \Cref{lemma:schur}).

\subsection{Dimension scaling via decoupling}
\label{sec:dimension-scaling}

For each fixed $N$, the same efficiently preparable state $\vecop(Y)/\sqrt{d}$ suffices for all $t>0$:

\begin{lemma}[Dimension scaling via decoupling]
    \label{lemma:dimension-scaling}
    Let $\din\coloneqq 2^q$ with $q\geq 1$, and let $N$ be a power of two with $2\leq N\leq 2\din$. Set $\ell\coloneqq\log(2\din/N)$, $L\coloneqq 2^\ell \din^\ell$, and $d\coloneqq NL^2$. Let $X$ be the amplitude matrix (\Cref{fact:amplitude}) of a pair of circuits $(Q_0,Q_1)$ whose registers $\sfA$ and $\sfR$ each have $q$ qubits. 
    Then there is an explicit real isometry $V$ (see \Cref{def:subset-controlled-addition}) satisfying
    \[ V\colon\sfI\to\sfI_1\otimes\sfI_2, \quad\text{where } \dim(\sfI)=\din, \dim(\sfI_1)=NL/2, \text{ and } \dim(\sfI_2)=L. \] The isometry is implementable with $O(\ell q)$ Hadamard, \CNOT, and Toffoli gates. 
    Apply $V$ independently to $\sfA$ and $\sfR$, obtaining output registers $(\sfA_1,\sfA_2)$ and $(\sfR_1,\sfR_2)$, respectively. Define the $d\times d$ matrix $Y$ by $\vecop(Y)/\sqrt{d} \coloneqq \ket{0}\otimes(V_{\sfA}\otimes V_{\sfR}\otimes I_{\sfC})\vecop(X)$, with rows indexed by a padding qubit together with $(\sfA_1,\sfR_2)$ and columns indexed by $(\sfC,\sfA_2,\sfR_1)$. Then $\norm{Y}_2^2=d$ and
    \[ \forall t>0, \quad \abs*{\frac{1}{d}F\rbra*{\frac{Y\PauliZ Y^\dagger}{t}}-\frac{1}{N}F\rbra*{\frac{N\rho_-}{t}}}\leq\frac{6}{t^2}. \]
\end{lemma}

We prove \Cref{lemma:dimension-scaling} in two steps. First, for an arbitrary isometry $V\colon\sfI\to\sfI_1\otimes\sfI_2$, we bound the single-cutoff approximation error in terms of the Hilbert--Schmidt decoupling error of $V$ (\Cref{lemma:decoupling-reduction}). Second, we construct the subset-controlled addition isometry (\Cref{def:subset-controlled-addition}) and show that it achieves the optimal decoupling error (\Cref{lemma:decoupling}).

\vspace{1em}

For any isometry $V\colon\sfI\to\sfI_1\otimes\sfI_2$ with $L\coloneqq\dim(\sfI_2)$, consider the complementary channels $\Phi(\Theta)\coloneqq\Tr_{\sfI_2}(V\Theta V^\dagger)$ and $\Psi(\Theta)\coloneqq\Tr_{\sfI_1}(V\Theta V^\dagger)$, and let $\calD(\Theta)\coloneqq\Tr(\Theta)I_L/L$ be the completely depolarizing channel from $\sfI$ to $\sfI_2$. For simplicity, we omit the tensor factor $\mathrm{id}_{\sfE}$ when applying these channels to operators on $\sfI\otimes\sfE$. Expanding an operator on $\sfI\otimes\sfE$ in the orthonormal basis $\cbra{\ket{j}\bra{k}}$ on $\sfE$ gives $\norm{(\Psi-\calD)\otimes\mathrm{id}_{\sfE}}_{2\to 2}=\norm{\Psi-\calD}_{2\to 2}$.

Moreover, for every operator $\Theta$ on $\sfI\otimes\sfE$ with $\Theta'\coloneqq\Tr_{\sfI}(\Theta)$, we have $\calD(\Theta)=(I_L/L)\otimes\Theta'$ and $\Tr_{\sfI_2}(\Psi(\Theta)-\calD(\Theta))=0$. Hence, $\Psi(\Theta)-\calD(\Theta)$ and $\calD(\Theta)$ are orthogonal in the Hilbert--Schmidt inner product, yielding the Pythagorean identity
\begin{equation}
    \label{eq:pythagorean-identity}
    L\norm{\Psi(\Theta)}_2^2-\norm{\Theta'}_2^2=L\norm{\Psi(\Theta)-\calD(\Theta)}_2^2\leq\gamma\norm{\Theta}_2^2,\quad\text{where } \gamma\coloneqq L\norm{\Psi-\calD}_{2\to 2}^2.
\end{equation}

\begin{lemma}[Error bound from Hilbert--Schmidt decoupling]
    \label{lemma:decoupling-reduction}
    With the register dimensions and notation of \Cref{lemma:dimension-scaling}, let $V\colon\sfI\to\sfI_1\otimes\sfI_2$ be any isometry and let $Y$ be the matrix constructed from $V$. Let $\gamma$ denote the decoupling error defined in \Cref{eq:pythagorean-identity}. Then $\norm{Y}_2^2=d$ and
    \[ \forall t>0,\quad \abs*{\frac{1}{d}F\rbra*{\frac{Y\PauliZ Y^\dagger}{t}}-\frac{1}{N}F\rbra*{\frac{N\rho_-}{t}}}\leq\frac{N\gamma(2+\gamma)}{t^2}. \]
\end{lemma}

\begin{proof}
The register dimensions give $Y\in\bbC^{d\times d}$, and $\norm{Y}_2^2=d\norm{X}_2^2=d$ since $V$ is isometric. 
Let $\Theta\coloneqq\frac{N}{2t}(\ketbra{\psi_0}{\psi_0}-\ketbra{\psi_1}{\psi_1})$ on $\sfA\otimes\sfR$, so that $\Tr_{\sfR}(\Theta)=N\rho_-/t$. By \Cref{fact:amplitude}, we obtain
\[ B \coloneqq \frac{Y\PauliZ Y^\dagger}{t} = \Tr_{\sfC,\sfA_2,\sfR_1}\rbra[\bigg]{ \frac{\PauliZ\vecop(Y)\vecop(Y)^\dagger}{t} } = \ketbra{0}{0}\otimes L^2\Psi_{\sfR}(\Theta_1), \quad\text{where } \Theta_1\coloneqq\Phi_{\sfA}(\Theta). \]

We introduce the averaged matrix $\widetilde{B}\coloneqq \ketbra{0}{0} \otimes L\Phi_{\sfA}(N\rho_-/t)\otimes I_{\sfR_2} = (L^{-1}\Tr_{\sfR_2}(B))\otimes I_{\sfR_2}$, where $\ketbra{0}{0}$ acts on the padding qubit, so that $F(\widetilde{B})=L\,F\rbra[\big]{L\Phi_{\sfA}(N\rho_-/t)}$. The triangle inequality splits the target error into two contributions:
\begin{equation}
    \label{eq:two-step-split}
    \abs*{\frac{1}{d}F(B)-\frac{1}{N}F\rbra*{\frac{N\rho_-}{t}}}\leq\frac{1}{d}\abs{F(B)-F(\widetilde{B})}+\frac{1}{N}\abs*{\frac{1}{L}F\rbra*{L\Phi_{\sfA}\rbra[\bigg]{\frac{N\rho_-}{t}}}-F\rbra*{\frac{N\rho_-}{t}}}.
\end{equation}

\parheading{Comparison and averaging bounds.} We first establish two shared bounds used for both terms in \Cref{eq:two-step-split}.
First, to convert Hilbert--Schmidt bounds into bounds on $F$, let $A$ and $C$ be Hermitian matrices satisfying $\Tr(f_\pm(A))\leq\Tr(f_\pm(C))$ for both. Since $\Tr(f_\pm(A))=\norm{A}_2^2\pm F(A)$, we obtain $\pm(F(A)-F(C))\leq\norm{C}_2^2-\norm{A}_2^2$, and hence
\begin{equation}
    \label{eq:comparison}
    \abs{F(C)-F(A)}\leq\norm{C}_2^2-\norm{A}_2^2.
\end{equation}

Second, we show that averaging over a register gives the required trace inequalities. For $h\in\cbra{f_+,f_-}$, \Cref{lemma:log-determinant-kernel}\ref{item:bounds} ensures that $h$ is smooth, even, convex on $\bbR$, and nondecreasing on $[0,\infty)$, with $h(0)=0$. Let $C$ be Hermitian on $\sfE\otimes\sfF$ with $\dim(\sfF)=L$ and set $A\coloneqq L^{-1}\Tr_{\sfF}(C)\otimes I_{\sfF}$. Then \Cref{lemma:Klein-inequality} yields
\begin{equation}
    \label{eq:average-trace}
    \Tr(h(C))-\Tr(h(A)) \geq \Tr\rbra*{(C-A)\,h'(A)}
    = \Tr_{\sfE}\rbra*{\Tr_{\sfF}(C-A)\,h'\rbra*{L^{-1}\Tr_{\sfF}(C)}}
    = 0.
\end{equation}
Here, the two equalities use $h'(A)=h'(L^{-1}\Tr_{\sfF}(C))\otimes I_{\sfF}$ and $\Tr_{\sfF}(C-A)=0$, respectively.

\parheading{Direct decoupling on $\sfR$.} To bound the first term in \Cref{eq:two-step-split}, we first bound $\sqrt{L}\norm{\Theta_1}_2$:
\begin{subequations}
\label{eq:theta1-norm}
\begin{align}
    \sqrt{L}\,\norm{\Theta_1}_2
    = \sqrt{L}\,\norm{\Phi_{\sfA}(\Theta)}_2
    &\leq \frac{N}{2t}\sum\nolimits_{z\in\binset}\sqrt{L}\,\norm{\Phi_{\sfA}(\ketbra{\psi_z}{\psi_z})}_2 \\
    &= \frac{N}{2t}\sum\nolimits_{z\in\binset}\sqrt{L}\,\norm{\Psi_{\sfA}(\rho_z)}_2 \\
    &\leq \frac{N}{2t}\sum\nolimits_{z\in\binset}\sqrt{1+\gamma\norm{\rho_z}_2^2}
    \leq \frac{N}{t}\sqrt{1+\gamma}.
\end{align}
\end{subequations}
Here, the first line follows from $\Phi_{\sfA}(\Theta)=\frac{N}{2t}\rbra{\Phi_{\sfA}(\ketbra{\psi_0}{\psi_0})-\Phi_{\sfA}(\ketbra{\psi_1}{\psi_1})}$ and the triangle inequality, the second line uses the Schmidt decomposition of $(V_{\sfA}\otimes I_{\sfR})\ket{\psi_z}$ across $\sfA_1\sfR\mid\sfA_2$ (as $\Tr_{\sfR}(\ketbra{\psi_z}{\psi_z})=\rho_z$), the last line applies \Cref{eq:pythagorean-identity} to $\rho_z$ and uses $\norm{\rho_z}_2^2\leq 1$.

We then bound $\abs{F(B)-F(\widetilde{B})}$ as follows:
\begin{align*}
    \abs{F(B)-F(\widetilde{B})}
    &\leq \norm{B}_2^2-\norm{\widetilde{B}}_2^2 \\
    &= L^3\rbra*{L\norm{\Psi_{\sfR}(\Theta_1)}_2^2-\norm{\Tr_{\sfR}(\Theta_1)}_2^2} \\
    &\leq L^3\gamma\norm{\Theta_1}_2^2 \\
    &\leq L^2\gamma(1+\gamma)\frac{N^2}{t^2}.
\end{align*}
Here, the first line follows from \Cref{eq:average-trace} (with $\sfF=\sfR_2$) and \Cref{eq:comparison} applied to $B$ and $\widetilde{B}$, the second line uses $\Tr_{\sfR}(\Theta_1)=\Phi_{\sfA}(\Tr_{\sfR}(\Theta))=\Phi_{\sfA}(N\rho_-/t)$ and $\norm{I_{\sfR_2}}_2^2=L$ to rewrite $\norm{\widetilde{B}}_2^2$, the third line applies \Cref{eq:pythagorean-identity} to $\Theta_1$, and the fourth line follows from \Cref{eq:theta1-norm}. Dividing by $d=NL^2$ bounds the first term in \Cref{eq:two-step-split} by $N\gamma(1+\gamma)/t^2$.

\parheading{Spectrum preservation on $\sfA$.} For the second term in \Cref{eq:two-step-split}, we first handle positive semidefinite inputs $P\succeq 0$ on $\sfI$. Introduce a purifying register $\sfE$ and a pure state $\ket{\varphi}$ on $\sfI\otimes\sfE$ with $\Tr_{\sfE}(\ketbra{\varphi}{\varphi})=P$. Then we have
\begin{subequations}
\label{eq:phi-purity}
\begin{align}
 L\norm{\Phi(P)}_2^2-\norm{P}_2^2
 &= L\norm{\Psi(\ketbra{\varphi}{\varphi})}_2^2-\norm{\Tr_{\sfI}(\ketbra{\varphi}{\varphi})}_2^2 \\
 &= L\norm{\Psi(\ketbra{\varphi}{\varphi})-\calD(\ketbra{\varphi}{\varphi})}_2^2 
 \leq \gamma\norm{\ketbra{\varphi}{\varphi}}_2^2 
 = \gamma\rbra{\Tr(P)}^2.
\end{align}
\end{subequations}
Here, the first line compares the nonzero spectra via the Schmidt decompositions of $(V\otimes I_{\sfE})\ket{\varphi}$ across $\sfI_1\mid\sfI_2\sfE$ and of $\ket{\varphi}$ across $\sfI\mid\sfE$, the second line uses \Cref{eq:pythagorean-identity} applied to $\ketbra{\varphi}{\varphi}$. Likewise, for $h\in\cbra{f_+,f_-}$, using the Schmidt decomposition of $\ket{\varphi}$ and $(V\otimes I_{\sfE})\ket{\varphi}$, we have
\begin{align*}
 \Tr\rbra{h(P\otimes I_L)}
 = L\Tr\rbra{h(\Tr_{\sfI}(\ketbra{\varphi}{\varphi}))} 
 &= \Tr\rbra*{h\rbra*{\Tr_{\sfI_2}\rbra{\Psi(\ketbra{\varphi}{\varphi})}\otimes I_{\sfI_2}}} \\
 &\leq \Tr\rbra{h(L\Psi(\ketbra{\varphi}{\varphi}))} 
 = \Tr\rbra{h(L\Phi(P))}.
\end{align*}
Here, the second line applies \Cref{eq:average-trace} to $C=L\Psi(\ketbra{\varphi}{\varphi})$ with $\sfF=\sfI_2$. Applying \Cref{eq:comparison} to $P\otimes I_L$ and $L\Phi(P)$ and dividing by $L$ therefore yields
\begin{equation}
\label{eq:psd-spectrum}
 \abs*{\frac{1}{L}F(L\Phi(P))-F(P)}\leq L\norm{\Phi(P)}_2^2-\norm{P}_2^2\qquad(P\succeq 0).
\end{equation}
To extend \Cref{eq:psd-spectrum} to the Hermitian matrix $N\rho_-/t$, consider any positive semidefinite matrices $A$ and $C$ of the same dimension, and let $\cbra{\ket{e_i}}$ be an eigenbasis of $A-C$ with diagonal entries $a_i\coloneqq\bra{e_i}A\ket{e_i}\geq 0$ and $c_i\coloneqq\bra{e_i}C\ket{e_i}\geq 0$. Writing $A_{\mathrm{diag}}\coloneqq\sum_i a_i\ketbra{e_i}{e_i}$ and $C_{\mathrm{diag}}\coloneqq\sum_i c_i\ketbra{e_i}{e_i}$, for $h\in\cbra{f_+,f_-}$, we obtain
\begin{align*}
 \Tr(h(A-C))
 = \sum\nolimits_i h(a_i-c_i)
 \leq \sum\nolimits_i \rbra{h(a_i)+h(c_i)}
 \leq \Tr(h(A))+\Tr(h(C)).
\end{align*}
Here, the first inequality uses $\abs{a_i-c_i}\leq\max\cbra{a_i,c_i}$ together with the evenness, nonnegativity, and monotonicity of $h$, and the last inequality follows from \Cref{lemma:Klein-inequality} applied to $(A,A_{\mathrm{diag}})$ and $(C,C_{\mathrm{diag}})$. Applying \Cref{eq:comparison} to $A-C$ and $A\oplus C$ therefore gives
\begin{equation}
\label{eq:psd-diff}
 \abs{F(A-C)-F(A)-F(C)}\leq\norm{A}_2^2+\norm{C}_2^2-\norm{A-C}_2^2=2\Tr(AC).
\end{equation}

Finally, split $\rho_-=\rho_-^+-\rho_-^-$ into its positive and negative parts $\rho_-^\pm\coloneqq(\abs{\rho_-}\pm\rho_-)/2\succeq 0$, so $\rho_-^+\rho_-^-=0$ and $\abs{\rho_-}=\rho_-^++\rho_-^-$. Setting $A\coloneqq\frac{NL}{t}\Phi_{\sfA}(\rho_-^+)$ and $C\coloneqq\frac{NL}{t}\Phi_{\sfA}(\rho_-^-)$, we obtain
\begin{align*}
    &\abs*{\frac{1}{L}F\rbra*{L\Phi_{\sfA}\rbra[\bigg]{\frac{N\rho_-}{t}}}-F\rbra[\bigg]{\frac{N\rho_-}{t}}}
    = \abs*{\frac{1}{L}F(A-C)-F\rbra[\bigg]{\frac{N\rho_-^+}{t}}-F\rbra[\bigg]{\frac{N\rho_-^-}{t}}} \\
    \leq~& \frac{1}{L}\abs{F(A-C)-F(A)-F(C)}+\abs*{\frac{1}{L}F(A)-F\rbra[\bigg]{\frac{N\rho_-^+}{t}}}+\abs*{\frac{1}{L}F(C)-F\rbra[\bigg]{\frac{N\rho_-^-}{t}}} \\
    \leq~& \frac{2\Tr(AC)+\norm{A}_2^2+\norm{C}_2^2}{L}-\frac{N^2}{t^2}\rbra*{\norm{\rho_-^+}_2^2+\norm{\rho_-^-}_2^2} \\
    =~& \frac{N^2}{t^2}\rbra*{L\norm{\Phi_{\sfA}(\abs{\rho_-})}_2^2-\norm{\abs{\rho_-}}_2^2} \\
    \leq~& \frac{\gamma N^2}{t^2}\norm{\rho_-}_1^2 \leq \frac{\gamma N^2}{t^2}.
\end{align*}
Here, the first line uses $A-C=L\Phi_{\sfA}(N\rho_-/t)$, the second line is the triangle inequality, the third line applies \Cref{eq:psd-diff} to $(A,C)$ and \Cref{eq:psd-spectrum} to $N\rho_-^+/t$ and $N\rho_-^-/t$, the fourth line uses $\norm{A+C}_2^2=\norm{A}_2^2+\norm{C}_2^2+2\Tr(AC)$, $A+C=\frac{NL}{t}\Phi_{\sfA}(\abs{\rho_-})$, and $\rho_-^+\rho_-^-=0$, and the fifth line uses \Cref{eq:phi-purity} applied to $\abs{\rho_-}$ (since $\Tr(\abs{\rho_-})=\norm{\rho_-}_1\leq 1$). Dividing by $N$ bounds the second term in \Cref{eq:two-step-split} by $N\gamma/t^2$. Adding the two bounds completes the proof.
\end{proof}

By \Cref{lemma:decoupling-reduction}, achieving an $O(1/t^2)$ approximation error independent of $N$ and $\din$ reduces to constructing an explicit isometry $V$ with $\gamma=O(1/N)$.

\begin{definition}[Subset-controlled addition]
    \label{def:subset-controlled-addition}
    Let $\din\coloneqq 2^q$ with $q\geq 1$ and $L\coloneqq 2^\ell \din^\ell$ with $\ell\geq 0$. For each subset $S\subseteq\{1,\ldots,\ell\}$, let $U_S$ be the permutation of $(\binset^q)^{1+\ell}$ mapping $(x,a_1,\ldots,a_\ell)$ to $(y,b_1,\ldots,b_\ell)$, where
    \[ y\coloneqq x\oplus\bigoplus_{i\in S}a_i,
        \quad\text{and}\quad
        b_i\coloneqq\begin{cases}a_i\oplus y,&\text{if }i\in S\\ a_i,&\text{if }i\notin S\end{cases}. \]
    The \emph{subset-controlled addition} isometry $V$ from a $q$-qubit register $\sfI$ to registers $(\sfI_1,\sfI_2)$, with $\dim(\sfI_1)=\din^{\ell+1}$ and $\dim(\sfI_2)=L$, is given by
    \[ V\ket{x}_{\sfI}\coloneqq\frac{1}{\sqrt{L}}\sum_{S}\ \sum_{a_1,\ldots,a_\ell}U_S\ket{x,a_1,\ldots,a_\ell}_{\sfI_1}\otimes\ket{a_1,\ldots,a_\ell,S}_{\sfI_2}. \]
\end{definition}

\begin{lemma}[Decoupling bound and optimality]
    \label{lemma:decoupling}
    Let $\din\geq 1$, $2\leq N\leq 2\din$, and $L\geq 1$ be integers with $NL$ even. Every isometry $V\colon\sfI\to\sfI_1\otimes\sfI_2$ with $\dim(\sfI)=\din$, $\dim(\sfI_1)=NL/2$, and $\dim(\sfI_2)=L$ satisfies $L\norm{\Psi-\calD}_{2\to 2}^2\geq \frac{2}{N}-\frac{1}{\din}$. When $\din=2^q$ and $N$ is a power of two, the subset-controlled addition isometry with $\ell\coloneqq\log(2\din/N)$ and $L=2^\ell\din^\ell$ achieves equality:
    \[ \text{For every matrix } \Theta \text{ on } \sfI, \quad L\norm{\Psi(\Theta)-\calD(\Theta)}_2^2= \rbra*{\frac{2}{N}-\frac{1}{\din}} \norm{\Theta}_2^2. \]
\end{lemma}

\begin{proof}
\parheading{Lower bound.} Let $\Pi\coloneqq\ketbra{\phi}{\phi}$ be a maximally entangled state of Schmidt rank $\din$ between $\sfI$ and a $\din$-dimensional reference $\sfE$, so that $\norm{\Pi}_2=1$ and $\Tr_{\sfI}(\Pi)=I_{\sfE}/\din$. In $(V\otimes I_{\sfE})\ket{\phi}$, the marginal $\omega\coloneqq\Psi(\Pi)$ on $\sfI_2\otimes\sfE$ is purified by $\sfI_1$ and thus has rank at most $NL/2$, so $\norm{\omega}_2^2\geq 2/(NL)$ by the Cauchy--Schwarz inequality. Hence, a direct calculation using \Cref{eq:pythagorean-identity} gives
\[ L\norm{\Psi-\calD}_{2\to 2}^2 
    \geq L\norm{\Psi(\Pi)-\calD(\Pi)}_2^2
    = L\norm{\omega}_2^2-\frac{1}{\din}
    \geq \frac{2}{N}-\frac{1}{\din}. \]

\parheading{Upper bound.} Note that $\dim(\sfI_1)=\din^{\ell+1}=NL/2$. Write $a=(a_1,\ldots,a_\ell)$, and for $c=(y,b_1,\ldots,b_\ell)$ let $(x_S(c),a_S(c))\coloneqq U_S^{-1}(c)$, so that $a_{S,i}(c)=b_i\oplus y$ for $i\in S$, $a_{S,i}(c)=b_i$ for $i\notin S$, and $x_S(c)=y\oplus\bigoplus_{i\in S}a_{S,i}(c)$. For any matrix $\Theta$ on $\sfI$, the $(S,S')$ block of $L\Psi(\Theta)$ is
\[ \sum_c\nolimits\Theta_{x_S(c),\,x_{S'}(c)}\ketbra{a_S(c)}{a_{S'}(c)}. \]
When $S=S'$, the bijection $U_S^{-1}$ turns this block into $\Tr(\Theta)I_{\din^\ell}$, which cancels $L\calD(\Theta)$. When $S\ne S'$, pick $i$ in the symmetric difference of $S$ and $S'$: then $a_{S,i}(c)\oplus a_{S',i}(c)=y$, so $(a_S(c),a_{S'}(c))$ determines $c$ and the summands occupy distinct entries of the block. Moreover, $x_S(c)=\bigoplus_{i\in S}b_i$ when $\abs{S}$ is odd and $x_S(c)=y\oplus\bigoplus_{i\in S}b_i$ when $\abs{S}$ is even. For $S\ne S'$, the binary coefficient vectors of $x_S(c)$ and $x_{S'}(c)$ on $(y,b_1,\ldots,b_\ell)$ are nonzero and distinct, hence linearly independent over $\bbF_2$, so $(x_S(c),x_{S'}(c))$ hits each pair in $(\binset^q)^2$ exactly $\din^{\ell-1}$ times as $c$ varies. Summing the squared norms over the $2^\ell(2^\ell-1)$ off-diagonal blocks gives
\[  L^2\norm{\Psi(\Theta)-\calD(\Theta)}_2^2
    = 2^\ell(2^\ell-1)\,\din^{\ell-1}\norm{\Theta}_2^2
    = L\rbra*{\frac{2^\ell-1}{\din}}\norm{\Theta}_2^2
    = L\rbra*{\frac{2}{N}-\frac{1}{\din}}\norm{\Theta}_2^2. \]
Here, the first equality holds because each pair in $(\binset^q)^2$ is hit $\din^{\ell-1}$ times in each off-diagonal block. We thus complete the proof.
\end{proof}

\begin{proof}[Proof of \Cref{lemma:dimension-scaling}]
Let $V$ be the subset-controlled addition isometry with $\ell\coloneqq\log(2\din/N)$. To implement $V$, prepare $\ell$ maximally entangled pairs of dimension $\din$ between $\sfI_1$ and $\sfI_2$ together with $\ell$ subset qubits in $\ket{+}$; controlled on the subset qubits, add the selected $a_i$ into $x$, and then add the resulting $y$ into the selected $a_i$. This circuit uses $O(\ell q)$ Hadamard, \CNOT, and Toffoli gates; in particular, $V$ is real. By \Cref{lemma:decoupling}, its decoupling error is $\gamma=2/N-1/\din<2/N\leq 1$, so \Cref{lemma:decoupling-reduction} yields an approximation error at most $N\gamma(2+\gamma)/t^2<6/t^2$.
\end{proof}

\subsection{Schur complement and noise perturbation}
\label{subsec:Schur-complement}

To access $F(Y\PauliZ Y^\dagger/t)$ via quantum circuits, we embed $Y$ and $\PauliZ Y^\dagger$ into a $2d\times 2d$ block matrix $M$ and approximate $\ln\det(MM^\dagger)$ using an unnormalized quantum entropy difference:

\begin{lemma}[Schur complement and noise perturbation]\label{lemma:schur}
    Let $d$ be a positive even integer and suppose that $0<\lambda\leq t$. Let $Y$ be a complex $d\times d$ matrix and set $\PauliZ\coloneqq\mathrm{diag}(I_{d/2},-I_{d/2})$. Define
    \begin{equation}\label{eq:schur}
        M\coloneqq\begin{pmatrix}\lambda I_d&\sqrt{\lambda}\,Y\\ \ii\sqrt{\lambda}\,\PauliZ Y^\dagger&tI_d\end{pmatrix}
        \quad\text{and}\quad
        B\coloneqq\frac{Y\PauliZ Y^\dagger}{t} .
    \end{equation}
    Then $\ln\det(MM^\dagger)=2d\ln(\lambda t)+F(B)$, and $0\leq\S(MM^\dagger)-\S(MM^\dagger+I_{2d})-2d-\ln\det(MM^\dagger)\leq 5(2d+\norm{Y}_2^2)/\lambda^2$. In particular, when $\norm{Y}_2^2=d$, combining the two relations yields
    \[ 0\leq\frac{\S(MM^\dagger)-\S(MM^\dagger+I_{2d})}{d}-2-2\ln(\lambda t)-\frac{1}{d}F(B)\leq\frac{15}{\lambda^2}. \]
\end{lemma}

\begin{proof}
We evaluate $\ln\det(MM^\dagger)$ via Schur's determinant formula, bound the noise-perturbation error via Klein's inequality, and control the small singular values of $M$ using the Hermitian part of a unitarily rotated matrix $UM$.

\parheading{The determinant.} The Schur complement of $M$ with respect to its lower-right block is
\[
 M/(tI_d)=\lambda I_d-\sqrt{\lambda}\,Y\cdot\frac{1}{t}\cdot\ii\sqrt{\lambda}\,\PauliZ Y^\dagger=\lambda(I_d-\ii B),
\]
so $\det M=t^d\lambda^d\det(I_d-\ii B)$ by \Cref{lemma:Schur-determinant}. As $B$ is Hermitian, we obtain $\abs{\det(I_d-\ii B)}^2=\det(I_d+B^2)$ and $\ln\det(MM^\dagger)=\ln\abs{\det M}^2=2d\ln(\lambda t)+F(B)$. In particular, $M$ is invertible.

\parheading{Noise perturbation.} We apply \Cref{lemma:Klein-inequality} to the positive definite matrices $MM^\dagger$ and $MM^\dagger+I_{2d}$ in both orders with $h(x)=x\ln x$. Since $h'(x)=1+\ln x$ and $\S(\omega)=-\Tr(h(\omega))$, combining the two inequalities gives the following bound: 
\begin{align*}
 0 &\leq \S(MM^\dagger)-\S(MM^\dagger+I_{2d})-2d-\ln\det(MM^\dagger) \\
   &\leq \ln\det(MM^\dagger+I_{2d})-\ln\det(MM^\dagger) \\
   &= \ln\det\rbra*{I_{2d}+(MM^\dagger)^{-1}} 
   = \sum_{i=1}^{2d}f\rbra*{\frac{1}{s_i(M)}}.
\end{align*}
Here, the last line follows by factoring out $MM^\dagger$ inside the determinant.

\parheading{Small singular values.} The matrix $U\coloneqq\mathrm{diag}(I_d,\ii\PauliZ)$ is unitary. Consequently, 
\[ UM=\begin{pmatrix}\lambda I_d&\sqrt{\lambda}\,Y\\ -\sqrt{\lambda}\,Y^\dagger&\ii t\PauliZ\end{pmatrix}
    \quad\text{and}\quad
    \frac{UM+(UM)^\dagger}{2}=\begin{pmatrix}\lambda I_d&0\\0&0\end{pmatrix}.\]
Let $\ket{z}=\ket{0}\ket{u}+\ket{1}\ket{v}$ be a unit right singular vector of $M$ with singular value $s$, where $\ket{u},\ket{v}\in\bbC^d$ satisfy $\norm{\ket{u}}^2+\norm{\ket{v}}^2=1$. Then, we obtain the following bounds:
\begin{subequations}
\label{eq:singular-block-bounds}
\begin{align}
    \lambda\norm{\ket{u}}^2 &= \Real\bra{z}UM\ket{z} \leq \norm{UM\ket{z}} = s, \\
    t\norm{\ket{v}}^2 &\leq s+\sqrt{\lambda}\norm{\ket{u}}\norm{Y\PauliZ\ket{v}} \leq s+\sqrt{s}\,\norm{Y\PauliZ\ket{v}}.
\end{align}
\end{subequations}
Here, the first bound uses $(UM+(UM)^\dagger)/2=\lambda I_d\oplus 0$, and the second bound follows from the triangle and Cauchy--Schwarz inequalities using $\abs{\bra{1}\bra{v}M\ket{z}}=\abs{t\norm{\ket{v}}^2+\ii\sqrt{\lambda}\bra{v}\PauliZ Y^\dagger\ket{u}}\leq s$.
Consequently, combining \Cref{eq:singular-block-bounds} gives
\[ \lambda\sqrt{f(1/s)}
    \leq \rbra*{\lambda\norm{\ket{u}}^2+t\norm{\ket{v}}^2}\sqrt{f(1/s)} 
    \leq \rbra*{2s+\sqrt{s}\,\norm{Y\PauliZ\ket{v}}}\sqrt{f(1/s)} 
    \leq 2+\norm{Y\PauliZ\ket{v}}. \]
Here, the first inequality uses $\lambda\leq t$, and the last inequality uses $f(1/s)\leq\min\cbra{s^{-2},s^{-1}}$ from \Cref{lemma:log-determinant-kernel}\ref{item:bounds}. Squaring via the Cauchy--Schwarz inequality yields 
\[ \lambda^2 f(1/s)\leq \rbra{2+\norm{Y\PauliZ\ket{v}}}^2 \leq 5\rbra{1+\norm{Y\PauliZ\ket{v}}^2}.\] 

Summing over an orthonormal basis $\{\ket{z_i}\}_{i=1}^{2d}$ of right singular vectors of $M$ gives
\[ \lambda^2\sum_{i=1}^{2d}f\rbra*{\frac{1}{s_i(M)}}\leq 5\rbra*{2d+\norm{Y\PauliZ}_2^2}=5\rbra*{2d+\norm{Y}_2^2}. \qedhere \]
\end{proof}

%%%%%%%%%%%%%%%%%%%%%%%%%%%%%%%%%%%%%%%%%%%%%%%%%%%%%%%%%%%%%%%%%%
\section{Assembling the \QED{} instance}\label{sec:reduction}

We now present the formal version of \Cref{thm:main-informal}:

\begin{theorem}[$\QSD\in\QSZK$ in the full natural regime]
\label{thm:main}
Let $a(n)$ and $b(n)$ be efficiently computable functions such that $0 \leq b(n)<a(n) \leq 1$. If $\Delta(n) \coloneqq a(n)-b(n) \geq 1/\!\poly(n)$ for all sufficiently large $n$, then there is a deterministic polynomial-time Karp reduction from $\QSD[a,b]$ to $\QED[g(n)]$, where $g(n)=\Omega\rbra{\Delta(n)^3/(n+\log(2/\Delta(n)))^2}$. 
Consequently, 
\[ \QSD[a,b]\in\QSZK \quad\text{whenever } a(n)-b(n)\geq 1/\!\poly(n).\]
\end{theorem}

Fix an integer precision parameter $r\geq 4$ (with $\varepsilon\coloneqq 2^{-r}\leq 1/16$) and a pair of $m$-qubit circuits $(Q_0,Q_1)$ with $k\geq 1$ output qubits (in \Cref{subsec:proof-main-theorem}, we choose $r$ from $\Delta(n)$ and set $k\coloneqq\max\{n,1\}$ by appending a dummy $\ket{0}$ output qubit when $n=0$). Throughout this section, we use the following shared parameters and per-cutoff matrices:
\begin{itemize}[leftmargin=*, itemsep=0.2em]
    \item \emph{Dyadic grid and cutoffs.} Let $J$ be the least power of two with $J\geq 16(k+r+1)$ (chosen large enough to suppress the small-cutoff integral tail below scale $2^{-k}$), and let $\lambda$ be the least power of four with $\lambda\geq 64J/\varepsilon$, so that $64J/\varepsilon\leq\lambda<256J/\varepsilon$, $\sqrt{\lambda}$ is an integer, and $4\lambda$ is a power of two. The $J\lambda$ \emph{cutoffs} are $u\coloneqq t/N_j$ for the cutoff indices $(j,t)$ with $j\in[J]$ and $\lambda\leq t<2\lambda$, where $N_j\coloneqq 2^{j+1}\leq 2^J$.
    \item \emph{Padded registers and dimension-scaled matrices $Y_j$.} Set $q\coloneqq\max\{k,m-k,J-1\}$ and $\din\coloneqq 2^q$ (so $N_j\leq 2^J\leq 2\din$), and pad both $\sfA$ and $\sfR$ with $\ket{0}$ ancillas to $q$ qubits each. For each $j\in[J]$, applying \Cref{lemma:dimension-scaling} at $N=N_j$ yields $\ell_j\coloneqq q-j$, $L_j\coloneqq(2\din)^{\ell_j}$, $d_j\coloneqq N_jL_j^2$, and a $d_j\times d_j$ matrix $Y_j$ satisfying $\norm{Y_j}_2^2=d_j$.
    \item \emph{Per-cutoff Schur matrices $M_{j,t}$.} For each cutoff index $(j,t)$, let $M_{j,t}$ denote the $2d_j\times 2d_j$ matrix $M$ of \Cref{lemma:schur} instantiated with $Y=Y_j$ and $d=d_j$.
\end{itemize}

\vspace{1em}
In the remainder of this section, we combine the single-cutoff estimates of \Cref{sec:one-scale} across all dyadic cutoffs to prove \Cref{thm:main}. In \Cref{sec:circuits}, we use equal-weight LCU to implement the difference between the single-cutoff entropy sums for two circuit pairs as the exact output entropy difference (Step~4, \Cref{lemma:quantum-circuits-implementation}). In \Cref{subsec:proof-main-theorem}, we bound the total discretization error over the dyadic grid (Step~1; \Cref{lemma:averaging-dyadic-cutoffs}) and pair the input circuits with a calibrated reference pair to complete the reduction.

\subsection{Circuit implementation via equal-weight LCU}\label{sec:circuits}

Given two quantum circuit pairs with matching register sizes, the following lemma constructs a single pair of trace-preserving quantum circuits whose output entropy difference, scaled by $16\lambda^2$, equals the difference between the two sums of single-cutoff terms:

\begin{lemma}[Quantum circuit implementation]
    \label{lemma:quantum-circuits-implementation}
    Consider two pairs of $m$-qubit quantum circuits $(Q^{(0)}_0,Q^{(0)}_1)$ and $(Q^{(1)}_0,Q^{(1)}_1)$ with $k\geq 1$ output qubits. For a given precision parameter $r\geq 4$, with $\varepsilon=2^{-r}$, let $M^{(0)}_{j,t}$ and $M^{(1)}_{j,t}$ be their respective matrices defined above. Given $r$ and the four circuit descriptions of total size $s$, one can construct, in deterministic time $\poly(s,1/\varepsilon)$, two quantum circuits $Q'_0$ and $Q'_1$ whose output states $\rho'_0$ and $\rho'_1$ satisfy
    \[ 16\lambda^2\rbra*{\S(\rho'_0)-\S(\rho'_1)}=\sum_{j\in[J]}\sum_{t=\lambda}^{2\lambda-1}\frac{1}{d_j}\sum_{c\in\binset}(-1)^c\rbra[\Big]{\S\rbra[\big]{M^{(c)}_{j,t}M^{(c)\dagger}_{j,t}}-\S\rbra[\big]{M^{(c)}_{j,t}M^{(c)\dagger}_{j,t}+I_{2d_j}}}. \]
\end{lemma}

\begin{proof}
We prepare a linear combination of $\vecop(M^{(c)}_{j,t})$ and $\vecop(I_{2d_j})$ for each pair $c\in\binset$ and cutoff index $(j,t)$, combine the resulting single-cutoff circuits by tensor product, compute the output entropy difference, and verify uniformity.

\parheading{Preparing $M_{j,t}$ and the noise.} Fix a quantum circuit pair and a cutoff index $(j,t)$. The rows and columns of $M_{j,t}$ are each indexed by a block qubit together with a $(\log d_j)$-qubit register. We use $4\lambda$ unitaries $W_x$ ($x\in[4\lambda]$), each acting on the row register, the column register, a single-qubit tag register $\sfT$, and a failure-flag qubit (all initialized to $\ket{0}$), as specified in \Cref{table:lcu-unitaries}.
\begin{table}[ht]
    \centering
    \renewcommand{\arraystretch}{1.2}
    \begin{tabular}{@{}cccc@{}}
    \toprule
    Block & Prepared state on (row, column) & $\sfT$ & Number of unitaries \\
    \midrule
    $(1,1)$ & $\vecop(I_{d_j})/\sqrt{d_j}$ & $\ket{0}$ & $\lambda$ \\
    $(2,2)$ & $\vecop(I_{d_j})/\sqrt{d_j}$ & $\ket{0}$ & $t$ \\
    $(1,2)$ & $\vecop(Y_j)/\sqrt{d_j}$ & $\ket{0}$ & $\sqrt{\lambda}$ \\
    $(2,1)$ & $\ii\vecop(\PauliZ Y_j^\dagger)/\sqrt{d_j}$ & $\ket{0}$ & $\sqrt{\lambda}$ \\
    $(1,1)$ and $(2,2)$ & $\vecop(I_{d_j})/\sqrt{d_j}$ & $\ket{1}$ & $1$ each \\
    None & Failure-flag qubit flipped to $\ket{1}$ & $\ket{0}$ & $4\lambda-(\lambda+t+2\sqrt{\lambda}+2)$ \\
    \bottomrule
    \end{tabular}
    \caption{The $4\lambda$ unitaries $W_x$ used in the equal-weight LCU for cutoff index $(j,t)$.}
    \label{table:lcu-unitaries}
\end{table}

Here, $\vecop(I_{d_j})/\sqrt{d_j}$ consists of $\log d_j$ maximally entangled qubit pairs, and $\vecop(Y_j)/\sqrt{d_j}$ is prepared directly as in \Cref{lemma:dimension-scaling} (including the padding row qubit $\ket{0}$). For the block vector $\ii\vecop(\PauliZ Y_j^\dagger)/\sqrt{d_j}$, we run the conjugated circuits $\overline{Q_z}$ (\Cref{fact:amplitude}\ref{thmitem:amplitude-prep}) together with the real isometry $V$ to obtain $\vecop(\overline{Y_j})/\sqrt{d_j}$, swap the row and column registers to form $\vecop(Y_j^\dagger)/\sqrt{d_j}$, and apply $\PauliZ$ along with the phase $\ii$ (an $S=T^2$ gate on an ancillary qubit in the state $\ket{1}$). Since $t\leq 2\lambda-1$ and $\lambda\geq 16$, the first five counts total at most $3\lambda+2\sqrt{\lambda}+1<4\lambda$, and each $W_x$ selects its case from $x$ via reversible integer comparisons that are subsequently uncomputed. Applying $H^{\otimes\log(4\lambda)}$ to an index register in $\ket{0}^{\otimes\log(4\lambda)}$, followed by $\sum_{x\in[4\lambda]}\ketbra{x}{x}\otimes W_x$ and $H^{\otimes\log(4\lambda)}$ again,\footnote{This is the equal-weight case of the linear combination of unitaries~\cite[Lemma~6]{CKS17}.} produces a state whose projection onto the all-zero state of the index register is $\frac{1}{4\lambda}\sum_{x\in[4\lambda]}W_x\ket{0}$. By \Cref{table:lcu-unitaries}, the component on which both the index register and the failure-flag qubit are zero is
\[ \frac{1}{4\lambda\sqrt{d_j}}\rbra*{\vecop(M_{j,t})\otimes\ket{0}_{\sfT}+\vecop(I_{2d_j})\otimes\ket{1}_{\sfT}}, \]
whose squared Euclidean norm is $p_\lambda(t)\coloneqq\frac{\norm{M_{j,t}}_2^2+2d_j}{16\lambda^2 d_j}=\frac{\lambda^2+t^2+2\lambda+2}{16\lambda^2}$, using $\norm{Y_j}_2^2=d_j$.

\parheading{The circuits.} For each pair $c\in\binset$, cutoff index $(j,t)$, and bit $b\in\binset$, the circuit $Q_{c,j,t,b}$ runs the above procedure for pair $c$ at $(j,t)$ and uses three clean ancillary registers initialized to $\ket{0}$: an output status qubit, an output copy qubit, and a backup register of the same size as the row register. Controlled on both the index register and the failure-flag qubit being zero, if $b=1$ it copies $\sfT$ via \CNOT{} into the output copy qubit (leaving that qubit in $\ket{0}$ when $b=0$). Controlled on the complementary failure event, it flips the output status qubit to $\ket{1}$ and swaps the row register with the clean backup register. Finally, it outputs the status qubit, the row register, and the copy qubit, tracing out all remaining registers (including $\sfT$ and the column register). We define
\[
 Q'_0\coloneqq\bigotimes_{j\in[J]}\bigotimes_{t=\lambda}^{2\lambda-1}\rbra*{Q_{0,j,t,1}\otimes Q_{1,j,t,0}}
 \quad\text{and}\quad
 Q'_1\coloneqq\bigotimes_{j\in[J]}\bigotimes_{t=\lambda}^{2\lambda-1}\rbra*{Q_{0,j,t,0}\otimes Q_{1,j,t,1}},
\]
so that $Q'_0$ dephases $\sfT$ on pair~$0$ and discards it on pair~$1$, while $Q'_1$ does the reverse.

\parheading{The entropy difference.} Let $\alpha_j\coloneqq 1/(16\lambda^2 d_j)$. Because the success condition depends only on computational-basis states of the discarded index and failure-flag registers, the output state of $Q_{c,j,t,b}$ is an orthogonal direct sum of $(1-p_\lambda(t))\ketbra{\bot}{\bot}$ on the $\ket{1}$-status failure subspace (where $\ket{\bot}\coloneqq\ket{1}\ket{0\cdots 0}\ket{0}$) and a state of trace $p_\lambda(t)$ on the $\ket{0}$-status subspace: tracing out $\sfT$ removes cross terms and tracing out the column register leaves $\alpha_j\rbra{M^{(c)}_{j,t}M^{(c)\dagger}_{j,t}\oplus I_{2d_j}}$ when $b=1$ and $\alpha_j\rbra{M^{(c)}_{j,t}M^{(c)\dagger}_{j,t}+I_{2d_j}}\otimes\ketbra{0}{0}$ when $b=0$. Since both outputs share the same failure block $(1-p_\lambda(t))\ketbra{\bot}{\bot}$ and the same trace $p_\lambda(t)$ on the remaining block, the failure and $\ln\alpha_j$ terms cancel; using $\S(I_{2d_j})=0$, the output entropy of $Q_{c,j,t,1}$ exceeds that of $Q_{c,j,t,0}$ by $\alpha_j\rbra[\big]{\S(M^{(c)}_{j,t}M^{(c)\dagger}_{j,t})-\S(M^{(c)}_{j,t}M^{(c)\dagger}_{j,t}+I_{2d_j})}$. Additivity of the von Neumann entropy under tensor products across all $(j,t)$ and $c\in\binset$, followed by multiplying by $16\lambda^2$, gives the claimed identity.

\parheading{Uniformity.} Each of $Q'_0$ and $Q'_1$ is a tensor product of $2J\lambda=O(J^2/\varepsilon)$ subcircuits $Q_{c,j,t,b}$. In each subcircuit, $c$ selects the input circuit pair, $j$ enters through the real isometry $V$ of $O(q^2)$ gates (\Cref{lemma:dimension-scaling}), and $t$ enters only through reversible integer comparisons; the equal-weight LCU uses $\log(4\lambda)$ index qubits, and each row or column register of $M^{(c)}_{j,t}$ uses $1+\log d_j=j+2+2(q+1)(q-j)=O(q^2)$ qubits. Since $k\leq m\leq s$ and $J=O(k+\log(1/\varepsilon))$ give $q=O(s+\log(1/\varepsilon))$, and every controlled gate admits an exact implementation over $\{H,T,\CNOT\}$, both $Q'_0$ and $Q'_1$ can be constructed in deterministic time $\poly(s,1/\varepsilon)$.
\end{proof}

\subsection{Proof of the main theorem}
\label{subsec:proof-main-theorem}

To relate the output entropy difference in \Cref{lemma:quantum-circuits-implementation} to the trace distance, we first bound the approximation error when summing the single-cutoff entropy differences over the dyadic grid. 

\begin{lemma}[Averaging over dyadic cutoffs]
    \label{lemma:averaging-dyadic-cutoffs}
    For every $m$-qubit circuit pair $(Q_0,Q_1)$ with $k\geq 1$ output qubits and every precision parameter $r\geq 4$ ($\varepsilon=2^{-r}$), we obtain
    \[ \abs*{\sum_{j\in[J]}\sum_{t=\lambda}^{2\lambda-1}\rbra*{\frac{\S(M_{j,t}M_{j,t}^\dagger)-\S(M_{j,t}M_{j,t}^\dagger+I_{2d_j})}{d_j}-2-2\ln(\lambda t)}-\pi\norm{\rho_-}_1}\leq\frac{22J+2}{\lambda}<\frac{\varepsilon}{2}. \]
\end{lemma}

\begin{proof}
Writing $\Delta_{j,t}\coloneqq\frac{1}{d_j}\rbra{\S(M_{j,t}M_{j,t}^\dagger)-\S(M_{j,t}M_{j,t}^\dagger+I_{2d_j})}-2-2\ln(\lambda t)$, we decompose the error along the approximation chain
\[
 \sum_{j\in[J]}\sum_{t=\lambda}^{2\lambda-1}\Delta_{j,t}
 \approx\sum_{j\in[J]}\sum_{t=\lambda}^{2\lambda-1}\frac{1}{N_j}\,F\rbra*{\frac{N_j\rho_-}{t}}
 \approx\int_{\lambda/2^J}^{\lambda}F\rbra*{\frac{\rho_-}{u}}\dd u
 \approx\int_0^\infty F\rbra*{\frac{\rho_-}{u}}\dd u
 =\pi\norm{\rho_-}_1,
\]
where the final equality is \Cref{lemma:log-determinant-kernel}\ref{item:integral}, and bound the single-cutoff errors, the Riemann-sum errors, and the two integral tails in turn:
\begin{itemize}[leftmargin=*, itemsep=0.2em]
    \item \emph{Single cutoffs.} By \Cref{lemma:dimension-scaling} and \Cref{lemma:schur} with $\norm{Y_j}_2^2=d_j$, each term $\Delta_{j,t}$ differs from $\frac{1}{N_j}F(N_j\rho_-/t)$ (via $\frac{1}{d_j}F(Y_j\PauliZ Y_j^\dagger/t)$) by at most $6/t^2+15/\lambda^2\leq 21/\lambda^2$, so summing over all $J\lambda$ cutoffs incurs error at most $21J/\lambda$.
    \item \emph{Riemann sums.} For each fixed $j\in[J]$, the function $v\mapsto\frac{1}{N_j}F(N_j\rho_-/v)$ is nonincreasing on $[\lambda,2\lambda]$, so its sum over $\lambda\leq t<2\lambda$ exceeds its integral over $[\lambda,2\lambda]$ by at most its value at $v=\lambda$, which is at most $\norm{\rho_-}_1/\lambda\leq 1/\lambda$ since $f(y)\leq\abs{y}$. Substituting $u=v/N_j$ transforms this integral into $\int_{\lambda/N_j}^{2\lambda/N_j}F(\rho_-/u)\,\dd u$; these $J$ intervals tile $[\lambda/2^J,\lambda)$ with total Riemann-sum error at most $J/\lambda$.
    \item \emph{Tails.} On $[\lambda,\infty)$, using $f(y)\leq y^2$ and $\norm{\rho_-}_2\leq\norm{\rho_-}_1\leq 1$ bounds the integral by $\norm{\rho_-}_2^2/\lambda\leq 1/\lambda$. On $(0,\lambda/2^J)$, using $f(y)\leq 2\sqrt{\abs{y}}$ and the Cauchy--Schwarz inequality over the at most $2^k$ nonzero eigenvalues $y_i$ of $\rho_-$ bounds the integral by $4\sum_i\sqrt{\abs{y_i}\lambda/2^J}\leq 4\sqrt{2^k\lambda/2^J}$, which is at most $1/\lambda$ provided $J\geq k+4+3\log\lambda$. Indeed, $J\geq 128$, $\log J\leq J/16$, and $k+r+1\leq J/16$ imply $\log\lambda\leq 8+\log J+r\leq 8+J/8$, and hence $k+4+3\log\lambda\leq J/16+28+3J/8\leq J$.
\end{itemize}

Summing these error bounds yields $(22J+2)/\lambda<32J/\lambda\leq\varepsilon/2$.
\end{proof}

\begin{proof}[Proof of \Cref{thm:main}]
Given an input pair $(Q_0,Q_1)$ on $m$ qubits with $n$ output qubits, we select a dyadic precision $\varepsilon=2^{-r}$ and threshold $\tau$ between $b(n)$ and $a(n)$, construct a reference circuit pair at trace distance $\tau$, and combine \Cref{lemma:quantum-circuits-implementation,lemma:averaging-dyadic-cutoffs} to produce a $\QED[g(n)]$ instance.

\parheading{The threshold.}
Try $r=1,2,\ldots$ with $\varepsilon\coloneqq 2^{-r}$. Approximate $a(n)$ and $b(n)$ to within $\varepsilon/4$, round each to a multiple of $\varepsilon/2$, and clip to $[0,1]$; the resulting $\hat a,\hat b\in[0,1]$ lie within $\varepsilon/2$ of $a(n),b(n)$. Stop at the first $r$ satisfying $\hat a-\hat b\geq 16\varepsilon$, and set $\tau\coloneqq(\hat a+\hat b)/2$. Since $\Delta(n)=a(n)-b(n)>0$, this search terminates, and $\hat a-\hat b\leq 1$ forces $\varepsilon\leq 1/16$ (so $r\geq 4$). Stopping at $r$ gives $\Delta(n)\geq(\hat a-\hat b)-\varepsilon\geq 15\varepsilon$, while failing at $r-1$ gives $\Delta(n)<32\varepsilon+2\varepsilon=34\varepsilon$; hence $r=O(\log(2/\Delta(n)))$. Moreover, $\abs{\tau-(a(n)+b(n))/2}\leq\varepsilon/2$ implies that $\td(\rho_0,\rho_1)-\tau$ is at least $\Delta(n)/2-\varepsilon/2\geq 7\varepsilon$ on \emph{yes} instances and at most $-7\varepsilon$ on \emph{no} instances.

\parheading{The reference pair.}
Set $k\coloneqq\max\{n,1\}$, appending a dummy $\ket{0}$ output qubit to both input circuits if $n=0$. Construct a reference pair $(Q^{(1)}_0,Q^{(1)}_1)$ with $k$ output qubits as follows: $Q^{(1)}_0$ applies $H^{\otimes(r+3)}$ to $r+3$ qubits of $\sfR$, reads their computational-basis value as an integer $x\in[2^{r+3}]$, flips the first qubit of $\sfA$ (initialized to $\ket{0}$) whenever $x\geq(1+\tau)2^{r+2}$, and leaves the remaining $k-1$ qubits of $\sfA$ in $\ket{0}$; $Q^{(1)}_1$ is $Q^{(1)}_0$ followed by a bit flip ($HT^4H$) on the first qubit of $\sfA$. Because $\tau=(\hat a+\hat b)/2$ is a multiple of $2^{-r-2}$, the two output states are $\mathrm{diag}\rbra{\frac{1+\tau}{2},\frac{1-\tau}{2}}\otimes\ketbra{0}{0}^{\otimes(k-1)}$ and $\mathrm{diag}\rbra{\frac{1-\tau}{2},\frac{1+\tau}{2}}\otimes\ketbra{0}{0}^{\otimes(k-1)}$, which have trace distance $\tau$. Pad $\sfR$ with $\ket{0}$ ancillas so that $(Q^{(0)}_0,Q^{(0)}_1)\coloneqq(Q_0,Q_1)$ and $(Q^{(1)}_0,Q^{(1)}_1)$ act on the same total number of qubits.

\parheading{The \QED{} instance.}
Apply \Cref{lemma:quantum-circuits-implementation} at precision $r$ to $(Q^{(0)}_0,Q^{(0)}_1)$ and $(Q^{(1)}_0,Q^{(1)}_1)$ to obtain $(Q'_0,Q'_1)$. Subtracting the two approximations in \Cref{lemma:averaging-dyadic-cutoffs} cancels the constants $2+2\ln(\lambda t)$, so $16\lambda^2\rbra{\S(\rho'_0)-\S(\rho'_1)}$ differs from $\pi\rbra{\td(\rho_0,\rho_1)-\tau}$ by less than $\varepsilon$, and is therefore strictly greater than $(7\pi-1)\varepsilon>20\varepsilon$ on \emph{yes} instances and strictly less than $-20\varepsilon$ on \emph{no} instances. Dividing by $16\lambda^2$ shows that $\S(\rho'_0)-\S(\rho'_1)$ has the required sign and magnitude exceeding
\[
 g(n)\coloneqq\frac{\varepsilon}{\lambda^2}>\frac{\varepsilon^3}{2^{16}J^2}=\Omega\rbra*{\frac{\Delta(n)^3}{\rbra{n+\log(2/\Delta(n))}^2}},
\]
using $\lambda<256J/\varepsilon$, $\varepsilon>\Delta(n)/34$, $J=O(k+\log(1/\varepsilon))$, and $k=\max\{n,1\}$ together with $\log(2/\Delta(n))\geq 1$. This gives a deterministic Karp reduction from $\QSD[a,b]$ to $\QED[g(n)]$ running in time $\poly(s,1/\varepsilon)=\poly(s,1/\Delta(n))$. Whenever $\Delta(n)\geq 1/\!\poly(n)$ for all sufficiently large $n$ (with the finitely many smaller $n$ contributing at most a constant), the reduction runs in deterministic polynomial time and $g(n)\geq 1/\!\poly(n)$, so \Cref{lemma:QED-in-QSZK} yields $\QSD[a,b]\in\QSZK$.
\end{proof}

%%%%%%%%%%%%%%%%%%%%%%%%%%%%%%%%%%%%%%%%%%%%%%%%%%%%%%%%%%%%%%%%%%
%%%%%%%%%%%%%%%%%%%%%%%%%%%%%%%%%%%%%%%%%%%%%%%%%%%%%%%%%%%%%%%%%%

% Acknowledgements
\section*{Acknowledgments}
\noindent
The author was supported in part by funding from the Swiss State Secretariat for Education, Research and Innovation (SERI). 
This work was also supported in part by a grant of access to OpenAI models through the ChatGPT for Academic Researchers program.

\section*{AI use disclosure}
\noindent
Large language model tools were used interactively at all stages of the preparation of this manuscript: from the earliest exploratory research stages to the final exposition and writing steps. The final manuscript was substantially revised by the author, who remains solely responsible for all mathematical claims, proofs, references, and conclusions.

%%%%%%%%%%%%%%%%%%%%%%%%%%%%%%%%%%%%%%%%%%%%%%%%%%%%%%%%%%%%%%%%%%
%%%%%%%%%%%%%%%%%%%%%%%%%%%%%%%%%%%%%%%%%%%%%%%%%%%%%%%%%%%%%%%%%%
\bibliographystyle{alphaurlQ}
\bibliography{qPolarization}

\end{document}